\documentclass[11pt]{article}
\usepackage{fullpage}
\usepackage[T1]{fontenc}
\usepackage{amsmath}
\usepackage{amsthm}
\usepackage{newtxtext}
\usepackage[varvw]{newtxmath}
\usepackage{graphicx}
\usepackage{xcolor,tikz}
\usetikzlibrary{arrows.meta,decorations.pathreplacing,patterns,plotmarks}
\tikzset{every picture/.append style={scale=1.35}}
\usepackage[hidelinks]{hyperref}
\definecolor{pgA}{HTML}{004488}   
\definecolor{pgB}{HTML}{BB5566}   
\definecolor{winfill}{HTML}{FFF5CC} 
\definecolor{ancfill}{HTML}{DDAA33} 
\newcommand{\sw}[1]{{\color{#1}\rule[-0.1em]{0.8em}{0.8em}}}

\newcommand{\R}{\mathbb R}
\newcommand{\VC}{\mathrm{VC}}
\newcommand{\row}{\mathrm{row}\,}
\newcommand{\col}{\mathrm{col}\,}
\newcommand{\Urow}{U_{\mathrm{row}}}
\newcommand{\rhoG}{\rho_{\mathrm{g}}}
\newcommand{\bx}[1]{\operatorname{box}(#1)}
\newcommand{\cc}[1]{\boldsymbol{#1}}   
\newcommand{\anc}[1]{\boldsymbol{#1}}  

\newtheorem{theorem}{Theorem}
\newtheorem{lemma}{Lemma}
\newtheorem{proposition}{Proposition}
\newtheorem{corollary}{Corollary}
\makeatletter
\newtheorem*{rep@lemma}{\rep@title}
\newenvironment{replemma}[1]{\def\rep@title{Lemma~\ref{#1}}\begin{rep@lemma}}{\end{rep@lemma}}
\makeatother

\newcommand{\keywords}[1]{\par\medskip\noindent\textbf{Keywords:} {\def\and{\unskip, }#1}}
\newcommand{\ackname}{Acknowledgments}
\newenvironment{credits}{\par\medskip\small\let\subsubsection\paragraph}{\par}

\begin{document}
\def\doi#1{\href{https://doi.org/#1}{\nolinkurl{https://doi.org/#1}}}
\title{The Jump Number of Two-Dimensional Interval Orders is NP-Complete}
\author{Jos\'e A. Soto\thanks{Supported by ANID-Chile via grants FB210005 and Fondecyt 1231669.} \\
  DIM and CMM (CNRS IRL2807),\\ Universidad de Chile
\and Claudio Telha\\
Universidad de los Andes, Chile}
\date{}
\maketitle
\begin{abstract}
The jump number $J$ of a partial order is the minimum number of consecutive incomparable pairs in a linear extension. Mitas (1991) proved that computing $J$ is NP-complete for interval orders. For two-dimensional orders, Bouchitt\'e and Habib (1989) and Ceroi (2003) posed opposite conjectures on its complexity.

We prove that computing $J$ is NP-complete already for two-dimensional interval orders. Our reduction is from Vertex Cover in Hamiltonian planar cubic graphs: given such a graph $G$ on $n$ vertices, we construct in polynomial time a two-dimensional interval order with jump number $3n/2+2+\VC(G)$, where $\VC(G)$ denotes the size of a minimum vertex cover.

On the positive side, we give a polynomial-time algorithm that achieves a factor-3 approximation of the jump number for all two-dimensional orders.

\end{abstract}

\section{Introduction}

A \emph{linear extension} of a finite poset $(X,<)$ is an ordering
$x_1,\dots,x_N$ such that $x_i<x_j$ implies $i<j$. Two consecutive elements
form a \emph{bump} if they are comparable and a \emph{jump} otherwise. The \emph{jump number}
$J(X)$ is the minimum number of jumps over all linear extensions, or
equivalently $N-1-b(X)$, where $b(X)$ is the maximum number of bumps.
A poset is an \emph{interval order} if its elements can be represented by
(closed) real intervals $I_x=[a_x,b_x]$ with $x<y$ if and only if $b_x<a_y$
(equivalently, it has no induced $2+2$~\cite{Fishburn70}). A poset is
\emph{two-dimensional} (2D) if it is the intersection of two linear
orders~\cite{DM41}. We represent such an order by a finite point set
$S\subset\R^2$ in general position (no two points share a coordinate), where $p<q$ if and only if $p_x<q_x$ and $p_y<q_y$,
and write $J(S)$ for its jump number.

Whether the jump number can be computed in polynomial time for 2D orders
has been a longstanding open question~\cite{Ceroi00,ST11,KS15,Kozma20}. Bouchitt\'e and Habib conjectured that it can~\cite{BH89}, while Ceroi conjectured
NP-completeness~\cite{Ceroi03}.
We resolve it by proving that the decision problem is NP-complete even
for 2D interval orders. This strengthens Mitas' result for interval
orders~\cite{Mit91}.

\begin{theorem}\label{thm:main}
Given a finite point set $S\subset\R^2$ with integer coordinates in general position whose
dominance order is an interval order, and an integer $k$, deciding whether $J(S)\le k$
is NP-complete.
\end{theorem}

\paragraph{Related work.}
Computing the jump number is NP-hard~\cite{Pul82},
even for orders of height two~\cite{BH87} and orders with chordal bipartite
comparability graphs~\cite{Mu90}. Within the class of 2D orders, polynomial-time
algorithms are known for series-parallel orders~\cite{CH79} and for 2D orders of
height two~\cite{SS87}.
For the maximum weighted bump variant, however, Ceroi proved NP-completeness
even for 2D orders~\cite{Ceroi03}.

The jump number arises in single-machine scheduling with precedence
constraints, where jumps represent setups between consecutive incomparable
jobs~\cite{CH80,Pul82}. In other scheduling problems, however, restricting
precedence constraints to dimension two can yield polynomial-time algorithms.
For minimizing the weighted sum of completion times,
$1|\mathit{prec}|\sum w_jC_j$, Correa and Schulz~\cite{CS05} proposed
a linear-ordering relaxation that is integral if and only if the precedence
order is 2D. By showing how to convert its integral solutions into feasible
schedules without increasing cost, Amb\"uhl and Mastrolilli~\cite{AM09}
obtained a polynomial-time algorithm for 2D orders, whereas the problem
remains NP-hard for interval orders~\cite{AMMS07,AMMS11}. Our result shows
that, unless P=NP, dimension two does not make the jump number tractable.

\paragraph{Our reduction.}
We reduce from vertex cover on simple plane cubic graphs with a given Hamiltonian
cycle. Its NP-hardness follows by complementation from the maximum
independent set result of Fleischner, Sabidussi, and
Sarvanov~\cite[Prop.~2.1]{FSS10}. The reduction relates the jump number
exactly to the vertex cover number $\VC(G)$.

\begin{theorem}\label{thm:reduction}
Given a simple plane cubic graph $G$ on $n$ vertices with a Hamiltonian
cycle, one can construct in polynomial time a two-dimensional interval
order $X_G$ with $11n/2+6$ elements, given as a point set with integer coordinates in
$\R^2$ in general position, such that $J(X_G)=3n/2+2+\VC(G)$.
\end{theorem}

Our construction builds on Mitas' canonical representation~\cite{Mit91},
where an interval order is viewed as a tableau with elements on or below
the diagonal, and potential bumps appear along the diagonal. In this
framework, certain groups of elements, called \emph{unsaturated components},
each force at least one bump to be omitted. We design an interval
order with one unsaturated component for each edge of $G$, and associate
each vertex with a designated potential bump (its \emph{door}). Giving up
the doors of a vertex cover accounts for all required losses, while
conversely, the bumps lost by any linear extension can be charged to a
vertex cover, yielding the identity
$J(X_G)=3n/2+2+\VC(G)$.

To realize this order in the plane, each interval $[l,r]$ is mapped to
$(r,l)$ or to its reflection $(l,r)$. This preserves the dominance order
as long as intervals that form a step (they overlap and neither contains the other) lie on opposite sides of the diagonal.
We assign each edge to one of two sides based on whether the chords lie inside or outside
the Hamiltonian cycle in the plane embedding. Planarity, together with a
choice of cells at each vertex that depends on these sides, ensures that no two intervals on the same side form a step.

\paragraph{Our approximation algorithm.}
For interval orders, the approximation ratio was improved from
$3/2$~\cite{Fel90,Mit91,Sys95} to below $89/60$~\cite{Kry13} and then
to $16/11$~\cite{YK15}. Although a $4/3$-approximation is known for
2D interval orders~\cite[Cor.~4.1.4]{Kry14}, the best previous guarantee
for general 2D orders was $N/\log\log N$~\cite{KS15}.
We give the first constant-factor approximation for general 2D orders: a polynomial-time $3$-approximation.

Our algorithm uses Ceroi's characterization
$J(S)=\rho(S)-1$~\cite{Ceroi03}, where $\rho(S)$ is the minimum number
of chains in a partition of $S$ with pairwise disjoint bounding boxes.
We compute by dynamic programming an optimal \emph{guillotine partition}, one obtained by recursive horizontal and vertical cuts.
Using a perturbation argument (Lemma~\ref{lem:perturb}) and a binary
space partitioning theorem for rectangles~\cite{BDM02}
(Theorem~\ref{thm:bdm}), we prove that this partition has at most
$3\rho(S)$ chains (Theorem~\ref{thm:three-approx}), which can be sorted into a linear extension (Lemma~\ref{lem:chain-order}).
A reduction given in Corollary~\ref{cor:jump-approx} converts this
guarantee into a $3$-approximation for $J(S)$.
\paragraph{Organization.}
Section~\ref{sec:tableau} introduces the tableau representation.
Section~\ref{sec:hardness} presents the reduction: the construction
(Section~\ref{subsec:construction}), the correspondence with vertex
cover (Section~\ref{subsec:bounds}), and the dimension-two realization
(Section~\ref{subsec:plane}). Section~\ref{sec:approx} describes the
approximation algorithm and proves its factor of~3. Appendix~\ref{app:pairing} gives proofs of
Lemmas~\ref{lem:count}, \ref{lem:pairing}, and~\ref{lem:p1p2}, and Appendix~\ref{app:ceroi}
derives $\rho(S)=J(S)+1$ from Ceroi's theorem.
\section{Tableau representation of interval orders}\label{sec:tableau}

The material in this section is based on Mitas~\cite{Mit91}. Canonical tableaux
provide a convenient geometric encoding of interval orders, in which bumps of a
linear extension can be drawn as monotone paths. We will use this encoding in
both directions: starting from an interval order $X$ we recall how to derive
its canonical interval representation and canonical tableau; conversely, in our
reduction we specify a tableau and then interpret it as defining an interval
order (as formalized below).

\paragraph{Canonical interval representation.}
Let $(X,<)$ be an interval order with $N$ elements, and let $e$ be the
number of distinct predecessor sets. The \emph{canonical interval
representation} assigns an integer interval $[l(p),r(p)]$ to each
$p\in X$, with both endpoint maps taking every value in
$\{0,\dots,e-1\}$.
To see that the predecessor sets are nested, fix any interval representation of
$X$ by closed intervals $I_p=[a_p,b_p]$. Since $q<p$ if and only if $b_q<a_p$, if
$a_p\le a_{p'}$ then $\{q:q<p\}\subseteq\{q:q<p'\}$. Thus the predecessor sets are
totally ordered by inclusion, and the same holds for successor sets. Since these
sets are determined solely by the order relation on $X$, the values $l(p)$ and
$r(p)$ depend only on $X$.

For each $p\in X$, let $l(p)$ be the
number of distinct predecessor sets strictly contained in that of $p$, and
let $r(p)$ be the number of distinct successor sets strictly containing
that of $p$. Assigning the integer interval $[l(p),r(p)]$ to each $p$
gives the canonical interval representation, satisfying
\begin{equation}\label{eq:canon}
  p<q \text{ if and only if } r(p)<l(q).
\end{equation}
The number $e$ of distinct predecessor sets equals the number of distinct
successor sets. Both $l$ and $r$ take every value in $\{0,\dots,e-1\}$.
In particular, minimal elements have $l(p)=0$, and maximal elements have
$r(p)=e-1$.

\paragraph{Canonical tableaux.}
The \emph{tableau} of $X$ is the $e\times e$ grid in which each element
$p$ occupies the \emph{cell} $[l(p),r(p)]$. The integers $0,\dots,e-1$
are called \emph{levels}. We draw cell $[l,r]$ at $(r,l)$, so that
$\row l$ is the horizontal line $y=l$ and $\col r$ is the vertical
line $x=r$. The cells $[k,k]$ form the \emph{diagonal} $y=x$, and all
occupied cells lie on or below it because $l(p)\le r(p)$.
Rows and columns are called \emph{lines}, with $\row i$ and $\col i$
distinct. For $1\le k\le e-1$, $\row k$ is \emph{adjacent} to
$\col k-1$ and $\col k$. By~\eqref{eq:canon}, $p<q$ implies
$l(p)\le r(p)<l(q)\le r(q)$, so the cell of $q$ lies above and to the right of that of $p$.

\paragraph{Constructing interval orders.}
Conversely, any placement of elements in cells $[l,r]$ of an $e\times e$ grid,
with $0\le l\le r\le e-1$ and every row and column occupied, defines an interval
order via~\eqref{eq:canon}. The row/column occupancy ensures that every level
$0,\dots,e-1$ occurs as a left endpoint and as a right endpoint. Consequently,
for an element in cell $[l,r]$, there are exactly $l$ distinct predecessor sets
strictly contained in its predecessor set, and exactly $r$ distinct successor
sets strictly containing its successor set. Hence the specified grid is the
canonical tableau of the resulting interval order.

In the reduction (and in all examples below) we restrict to tableaux with at
most one element per cell, and we identify each element with its occupied cell.

\begin{figure}[t]
\centering
\begin{minipage}[t]{0.49\textwidth}\centering\begin{tikzpicture}[x=0.42cm,y=0.42cm]
\draw[gray!35,line width=0.4pt] (0,0) grid[step=1] (9,9);
\draw[gray!70] (0,0) -- (9,9);
\fill[gray!50] (0.0,0.0) rectangle (1.0,1.0);
\fill[pgA] (1.0,0.0) rectangle (2.0,1.0);
\fill[pgA] (2.0,1.0) rectangle (3.0,2.0);
\fill[pgA] (4.0,2.0) rectangle (5.0,3.0);
\fill[gray!50] (5.0,2.0) rectangle (6.0,3.0);
\fill[pgA] (3.0,3.0) rectangle (4.0,4.0);
\fill[gray!50] (8.0,3.0) rectangle (9.0,4.0);
\fill[gray!50] (8.0,4.0) rectangle (9.0,5.0);
\fill[pgA] (6.0,5.0) rectangle (7.0,6.0);
\fill[pgA] (7.0,6.0) rectangle (8.0,7.0);
\fill[pgA] (8.0,7.0) rectangle (9.0,8.0);
\fill[pgA] (8.0,8.0) rectangle (9.0,9.0);
\draw[-{Stealth[length=4pt]},black!80,line width=1.6pt] (1.5,0.5) -- (1.5,1.5) -- (2.5,2.5) -- (4.5,2.5);
\draw[-{Stealth[length=4pt]},black!80,line width=1.6pt] (2.5,1.5) -- (2.5,2.5) -- (3.5,3.5) -- (3.5,3.5) -- (3.5,3.5) -- (5.5,5.5) -- (6.5,5.5) -- (6.5,6.5) -- (7.5,7.5) -- (8.5,7.5);
\draw[-{Stealth[length=4pt]},black!80,line width=1.6pt] (7.5,6.5) -- (7.5,7.5) -- (8.5,8.5) -- (8.5,8.5);
\fill[gray!70] (0.5,0.5) circle (0.07);
\fill[gray!70] (1.5,1.5) circle (0.07);
\fill[gray!70] (2.5,2.5) circle (0.07);
\fill[gray!70] (3.5,3.5) circle (0.07);
\fill[gray!70] (4.5,4.5) circle (0.07);
\fill[gray!70] (5.5,5.5) circle (0.07);
\fill[gray!70] (6.5,6.5) circle (0.07);
\fill[gray!70] (7.5,7.5) circle (0.07);
\fill[gray!70] (8.5,8.5) circle (0.07);
\node[font=\small\bfseries] at (0.5,1.5) {$+$};
\node[font=\small\bfseries] at (4.5,4.5) {$+$};
\node[font=\small\bfseries] at (5.5,6.5) {$+$};
\draw[black,fill=white,line width=0.8pt] (1.5,2.5) circle (0.14);
\draw[black,fill=white,line width=0.8pt] (2.5,3.5) circle (0.14);
\draw[black,fill=white,line width=0.8pt] (3.5,5.5) circle (0.14);
\draw[black,fill=white,line width=0.8pt] (6.5,7.5) circle (0.14);
\draw[black,fill=white,line width=0.8pt] (7.5,8.5) circle (0.14);
\node[font=\scriptsize] at (4.5,-1.5) {$\col r$};
\node[font=\scriptsize,rotate=90] at (-1.55,4.5) {$\row l$};
\node[font=\scriptsize,black] at (-0.55,0.5) {0};
\node[font=\scriptsize,black,draw=black,line width=0.35pt,inner sep=0.8pt,font=\scriptsize\bfseries] at (0.5,-0.5) {0};
\node[font=\scriptsize,black,draw=black,line width=0.35pt,inner sep=0.8pt,font=\scriptsize\bfseries] at (-0.55,1.5) {1};
\node[font=\scriptsize,black] at (1.5,-0.5) {1};
\node[font=\scriptsize,black] at (-0.55,2.5) {2};
\node[font=\scriptsize,black] at (2.5,-0.5) {2};
\node[font=\scriptsize,black] at (-0.55,3.5) {3};
\node[font=\scriptsize,black] at (3.5,-0.5) {3};
\node[font=\scriptsize,black,draw=black,line width=0.35pt,inner sep=0.8pt,font=\scriptsize\bfseries] at (-0.55,4.5) {4};
\node[font=\scriptsize,black,draw=black,line width=0.35pt,inner sep=0.8pt,font=\scriptsize\bfseries] at (4.5,-0.5) {4};
\node[font=\scriptsize,black] at (-0.55,5.5) {5};
\node[font=\scriptsize,black,draw=black,line width=0.35pt,inner sep=0.8pt,font=\scriptsize\bfseries] at (5.5,-0.5) {5};
\node[font=\scriptsize,black,draw=black,line width=0.35pt,inner sep=0.8pt,font=\scriptsize\bfseries] at (-0.55,6.5) {6};
\node[font=\scriptsize,black] at (6.5,-0.5) {6};
\node[font=\scriptsize,black] at (-0.55,7.5) {7};
\node[font=\scriptsize,black] at (7.5,-0.5) {7};
\node[font=\scriptsize,black] at (-0.55,8.5) {8};
\node[font=\scriptsize,black] at (8.5,-0.5) {8};
\end{tikzpicture}\\[2pt]
{\small (a) the bumps of $L$}\end{minipage}\hfill
\begin{minipage}[t]{0.49\textwidth}\centering\begin{tikzpicture}[x=0.42cm,y=0.42cm]
\draw[gray!35,line width=0.4pt] (0,0) grid[step=1] (9,9);
\draw[gray!70] (0,0) -- (9,9);
\fill[gray!50] (0.0,0.0) rectangle (1.0,1.0);
\fill[gray!50] (1.0,0.0) rectangle (2.0,1.0);
\fill[pgA] (2.0,1.0) rectangle (3.0,2.0);
\fill[pgA] (4.0,2.0) rectangle (5.0,3.0);
\fill[pgA] (5.0,2.0) rectangle (6.0,3.0);
\fill[gray!50] (3.0,3.0) rectangle (4.0,4.0);
\fill[gray!50] (8.0,3.0) rectangle (9.0,4.0);
\fill[gray!50] (8.0,4.0) rectangle (9.0,5.0);
\fill[white] (6.07,5.07) rectangle (6.93,5.93); \draw[pgB,line width=0.9pt] (6.07,5.07) rectangle (6.93,5.93);
\fill[pgA] (7.0,6.0) rectangle (8.0,7.0);
\fill[gray!50] (8.0,7.0) rectangle (9.0,8.0);
\fill[gray!50] (8.0,8.0) rectangle (9.0,9.0);
\draw[black!65,line width=1.4pt] (0.5,0.5) -- (1.5,0.5);
\draw[black!65,line width=1.4pt] (4.5,2.5) -- (5.5,2.5);
\draw[black!65,line width=1.4pt] (3.5,3.5) -- (8.5,3.5);
\draw[black!65,line width=1.4pt] (8.5,3.5) -- (8.5,4.5);
\draw[black!65,line width=1.4pt] (8.5,4.5) -- (8.5,7.5);
\draw[black!65,line width=1.4pt] (8.5,7.5) -- (8.5,8.5);
\fill[black!65] (0.5,0.5) circle (0.1);
\fill[black!65] (1.5,0.5) circle (0.1);
\fill[black!65] (2.5,1.5) circle (0.1);
\fill[black!65] (4.5,2.5) circle (0.1);
\fill[black!65] (5.5,2.5) circle (0.1);
\fill[black!65] (3.5,3.5) circle (0.1);
\fill[black!65] (8.5,3.5) circle (0.1);
\fill[black!65] (8.5,4.5) circle (0.1);
\fill[black!65] (6.5,5.5) circle (0.1);
\fill[black!65] (7.5,6.5) circle (0.1);
\fill[black!65] (8.5,7.5) circle (0.1);
\fill[black!65] (8.5,8.5) circle (0.1);
\node[font=\scriptsize,black,fill=white,inner sep=0.8pt] at (3.5,1.5) {(P1)};
\node[font=\scriptsize,black,fill=white,inner sep=0.8pt] at (6.5,2.5) {(P1)};
\node[font=\scriptsize,black,fill=white,inner sep=0.8pt] at (7.5,5.5) {(P2)};
\node[font=\scriptsize,black,fill=white,inner sep=0.8pt] at (7.5,7.5) {(P1)};
\node[font=\scriptsize] at (4.5,-1.5) {$\col r$};
\node[font=\scriptsize,rotate=90] at (-1.55,4.5) {$\row l$};
\node[font=\scriptsize,black] at (-0.55,0.5) {0};
\node[font=\scriptsize,black,draw=black,line width=0.35pt,inner sep=0.8pt,font=\scriptsize\bfseries] at (0.5,-0.5) {0};
\node[font=\scriptsize,black,draw=black,line width=0.35pt,inner sep=0.8pt,font=\scriptsize\bfseries] at (-0.55,1.5) {1};
\node[font=\scriptsize,black] at (1.5,-0.5) {1};
\node[font=\scriptsize,black] at (-0.55,2.5) {2};
\node[font=\scriptsize,black] at (2.5,-0.5) {2};
\node[font=\scriptsize,black] at (-0.55,3.5) {3};
\node[font=\scriptsize,black] at (3.5,-0.5) {3};
\node[font=\scriptsize,black,draw=black,line width=0.35pt,inner sep=0.8pt,font=\scriptsize\bfseries] at (-0.55,4.5) {4};
\node[font=\scriptsize,black,draw=black,line width=0.35pt,inner sep=0.8pt,font=\scriptsize\bfseries] at (4.5,-0.5) {4};
\node[font=\scriptsize,black] at (-0.55,5.5) {5};
\node[font=\scriptsize,black,draw=black,line width=0.35pt,inner sep=0.8pt,font=\scriptsize\bfseries] at (5.5,-0.5) {5};
\node[font=\scriptsize,black,draw=black,line width=0.35pt,inner sep=0.8pt,font=\scriptsize\bfseries] at (-0.55,6.5) {6};
\node[font=\scriptsize,black] at (6.5,-0.5) {6};
\node[font=\scriptsize,black] at (-0.55,7.5) {7};
\node[font=\scriptsize,black] at (7.5,-0.5) {7};
\node[font=\scriptsize,black] at (-0.55,8.5) {8};
\node[font=\scriptsize,black] at (8.5,-0.5) {8};
\end{tikzpicture}\\[2pt]
{\small (b) components of the tableau graph}\end{minipage}
\caption{
(a) Linear extension
$L=[0,0]\mid\allowbreak[0,1]\,[2,4]\mid\allowbreak[2,5]\mid\allowbreak[1,2]\,[3,3]\,[5,6]\,[7,8]
\mid\allowbreak[3,8]\mid\allowbreak[4,8]\mid\allowbreak[6,7]\,[8,8]$ (jumps marked by bars); bumps are drawn as paths through \sw{pgA} cells and hollow dots at corner points; $+$ marks paired unused lines (boxed; Lemma~\ref{lem:pairing}).
(b) Saturated components are \sw{gray!50}; unsaturated ones are labeled with their property with respect to $L$, filled \sw{pgA} for (P1) and outlined \sw{pgB} for (P2).}
\label{fig:cells}
\end{figure}
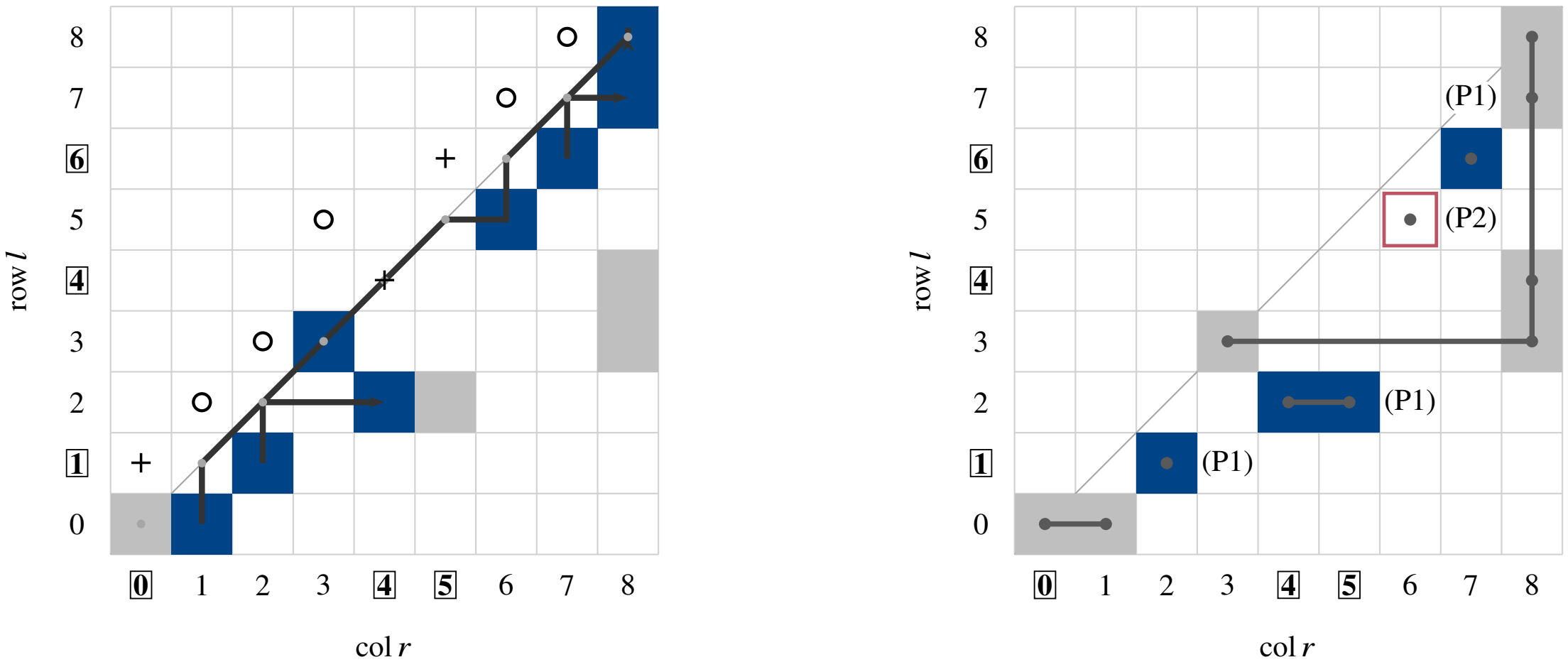

\paragraph{Bumps on the tableau.} Let $L$ be a linear extension of $X$. To each bump $(s,t)$ of $L$, with $s<t$, we
associate the \emph{corner point} $(r(s),l(t))\in\R^2$, which lies strictly above the
diagonal since $r(s)<l(t)$ by~\eqref{eq:canon}. We say that the bump \emph{uses} the
lines $\col r(s)$ and $\row l(t)$ intersecting at its corner point. In Figure~\ref{fig:cells}(a), each bump is drawn as a path from the cell of
$s$ vertically to the diagonal along $\col r(s)$, along the diagonal,
and horizontally to the cell of $t$ along $\row l(t)$.

If $(s_1,t_1),\dots,(s_m,t_m)$ are the bumps of $L$ in the order in which they appear
along $L$, then $t_k$ is $s_{k+1}$ or comes before it in $L$, so $s_{k+1}\not<t_k$,
which by~\eqref{eq:canon} implies
\begin{equation}\label{eq:gaps}
  r(s_1)<l(t_1)\le r(s_2)<l(t_2)\le\dots\le r(s_m)<l(t_m).
\end{equation}
Thus, the diagonal segments occur in order along $y=x$ and have
disjoint interiors.
A line of the tableau is \emph{used} by $L$ if some bump uses it, and \emph{unused}
otherwise. Because $0\le r(s)<l(t)\le e-1$ for every bump, the lines $\row 0$ and
$\col e-1$ are always unused. We denote by $\Urow(L)$ the set of unused rows among
$\row 1,\dots,\row e-1$.
\begin{lemma}[{\cite[Theorem~2]{Mit91}}]\label{lem:count}
Distinct bumps of a linear extension $L$ use distinct columns and  rows. Hence $L$
has $e-1-|\Urow(L)|$ bumps and $N-e+|\Urow(L)|$ jumps.
\end{lemma}
The ordering in~\eqref{eq:gaps} yields the following pairing property
observed by Mitas. The proofs of
Lemmas~\ref{lem:count} and~\ref{lem:pairing} are given in
Appendix~\ref{app:pairing}.

\begin{lemma}[{\cite[p.~126]{Mit91}}]\label{lem:pairing}
For every linear extension $L$, the unused lines other than $\row 0$ and $\col e-1$ can be
partitioned into $|\Urow(L)|$ pairs of adjacent lines.
\end{lemma}
In Figure~\ref{fig:cells}(a), hollow dots mark bump corners, and $+$ marks
intersections of paired unused lines. These $e-1$ points occupy distinct
rows and columns, covering every line except $\row 0$ and $\col e-1$.

\paragraph{Components and bump sequences.}
The \emph{tableau graph} of $X$ has the occupied cells as vertices, and an edge
between two cells that lie in the same line (row or column) with no other cell
between them. A connected component of the tableau graph is
\emph{saturated} if it contains a cycle, a cell on the diagonal (that is, $l=r$), a cell in
$\row 0$ or in $\col e-1$, or a cell occupied by more than one element; otherwise it
is \emph{unsaturated}. We say that a set of cells, such as a component,
\emph{meets} a line if it contains a cell in that line. With respect to a linear extension
$L$, an unsaturated component $C$ is said to have property
\begin{itemize}
\item[(P1)] if $C$ meets a row or a column unused by $L$;
\item[(P2)] if $C$ contains a cell $[j,j+q]$, with $q\ge 1$, such that the columns
$\col j,\dots,\col j+q-1$ and the rows $\row j+1,\dots,\row j+q$ are all unused by $L$.
\end{itemize}

\begin{lemma}[{\cite[Lemma~7]{Mit91}}]\label{lem:p1p2}
For every linear extension $L$, every unsaturated component has property (P1) or (P2) with
respect to $L$.
\end{lemma}

Since an unsaturated component $C$ is a tree, its $|C|$ cells meet $|C|+1$ lines.
Thus, either one of its lines is unused, giving (P1), or a cell belongs
to two bumps, forcing (P2) by~\eqref{eq:gaps}. The full proof is given
in Appendix~\ref{app:pairing}.

To state the converse of Lemma~\ref{lem:p1p2}, we define a \emph{bump sequence} as a set
$T=\{(r_1,l_1),\dots,(r_m,l_m)\}$ of pairs of levels satisfying
$0\le r_1<l_1\le r_2<l_2\le\dots\le r_m<l_m\le e-1$.
By~\eqref{eq:gaps}, the bump corners of any linear extension form
a bump sequence. The lines \emph{used} by $T$ are $\col r_k$ and
$\row l_k$ for $1\le k\le m$. All other lines are \emph{unused},
and properties (P1) and (P2) extend to $T$ using these definitions. 

\begin{lemma}[{\cite[Lemma~10]{Mit91}}]\label{fact:realize}
If every unsaturated component has property (P1) or (P2) for a bump sequence $T$, then
some linear extension has at least $|T|$ bumps.
\end{lemma}

Lemmas~\ref{lem:count}, \ref{lem:p1p2}, and~\ref{fact:realize}
show that the maximum number of bumps equals the maximum size of a
bump sequence satisfying (P1) or (P2) on every unsaturated component.

\section{NP-completeness of the jump number of 2D interval orders}\label{sec:hardness}

In this section we prove Theorems~\ref{thm:main} and~\ref{thm:reduction}. The proof is
divided into three parts: Section~\ref{subsec:construction} constructs the canonical tableau of an
interval order $X_G$ from a simple plane cubic graph $G$ given with a Hamiltonian cycle;
Section~\ref{subsec:bounds} establishes the identity
$J(X_G)=3n/2+2+\VC(G)$; and Section~\ref{subsec:plane} realizes $X_G$ as the
dominance order of a planar point set $S_G$ in general position, certifying that $X_G$ has dimension
at most two.

\subsection{Construction of the canonical tableau of \texorpdfstring{$X_G$}{X\_G}}\label{subsec:construction}

Given a simple plane cubic graph $G$ on $n$ vertices with a Hamiltonian cycle, we construct an
interval order $X_G$ by specifying the set of occupied cells in an $e\times e$ grid, with $e=4n+4$.
Each edge of $G$ is assigned a set of occupied cells forming an unsaturated component of
the tableau graph, while additional \emph{filler} cells form the saturated components.

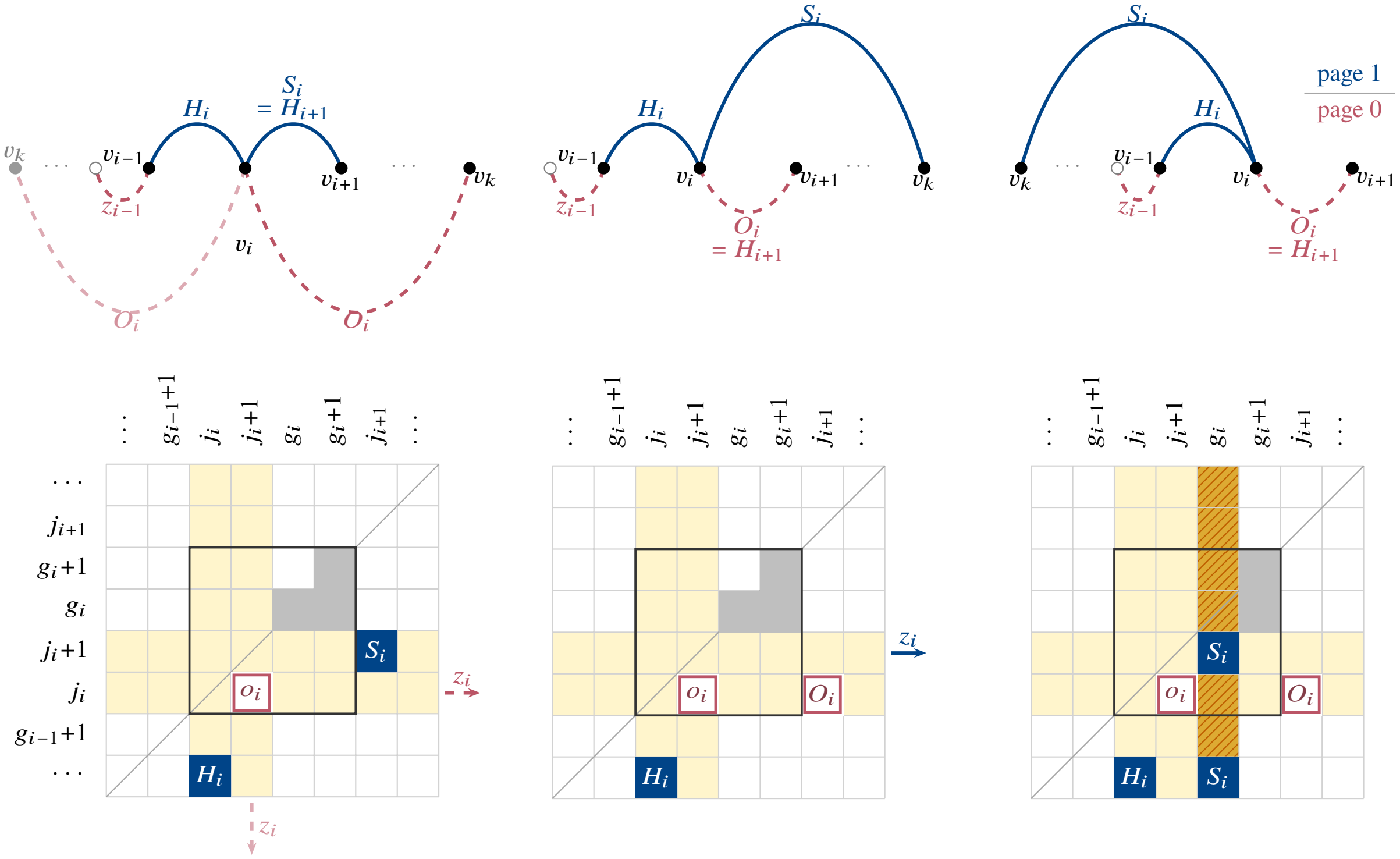
\begin{figure}[t]
\centering
\newcommand{\gap}[1]{\node[font=\tiny,gray,inner sep=0pt] at (#1,0) {$\cdots$};}
\newcommand{\pagekey}[3]{
\draw[gray!70,line width=0.5pt] (#1,#3) -- (#2,#3);
\node[font=\scriptsize,pgA,anchor=south,inner sep=2pt] at ({(#1+#2)/2},#3) {page~$1$};
\node[font=\scriptsize,pgB,anchor=north,inner sep=2pt] at ({(#1+#2)/2},#3) {page~$0$};}
\newcommand{\hprev}{
\draw[pgA,line width=1.1pt] (0,0) .. controls (0.22,0.55) and (0.68,0.55) .. (0.9,0);
\node[font=\scriptsize,pgA,anchor=south,inner sep=0pt] at (0.45,0.45) {$H_i$};}
\newcommand{\zprev}[1]{
\draw[pgB,dashed,line width=1.1pt] (0,0) .. controls (-0.1,-0.4) and (#1+0.1,-0.4) .. (#1,0);
\node[font=\scriptsize,pgB,anchor=north,inner sep=1pt] at (#1/2,-0.28) {$z_{i-1}$};
\fill[white] (#1,0) circle (1.4pt); \draw[gray] (#1,0) circle (1.4pt);}
\newcommand{\hnext}[1]{
\ifx#1S\draw[pgA,line width=1.1pt] (0.9,0) .. controls (1.12,0.55) and (1.58,0.55) .. (1.8,0);
\node[font=\scriptsize,pgA,align=center,anchor=south,inner sep=0pt] at (1.35,0.45) {$S_i$\\[-2pt]$=H_{i+1}$};
\else\draw[pgB,dashed,line width=1.1pt] (0.9,0) .. controls (1.12,-0.55) and (1.58,-0.55) .. (1.8,0);
\node[font=\scriptsize,pgB,align=center,anchor=north,inner sep=0pt] at (1.35,-0.45) {$O_i$\\[-2pt]$=H_{i+1}$};\fi}
\newcommand{\vtx}[1]{\fill (#1,0) circle (1.5pt);}
\newcommand{\spinebox}[2]{\pgfresetboundingbox\useasboundingbox (#1,-1.6) rectangle (#2,1.6);}
\newcommand{\blockbase}{\fill[winfill] (2,0) rectangle (4,8); \fill[winfill] (0,2) rectangle (8,4);}
\newcommand{\blockanchor}{\fill[ancfill] (4,0) rectangle (5,8); \fill[pattern=north east lines,pattern color=orange!75!black] (4,0) rectangle (5,8);}
\newcommand{\blockcore}{%
\draw[gray!35,line width=0.4pt] (0,0) grid[step=1] (8,8);
\draw[gray!70] (0,0) -- (8,8);
\fill[pgA] (2,0) rectangle (3,1); \node[white,font=\scriptsize] at (2.5,0.5) {$H_i$};
\fill[white] (3,2) rectangle (4,3); \draw[pgB,line width=0.9pt] (3.07,2.07) rectangle (3.93,2.93);
\node[pgB!70!black,font=\scriptsize] at (3.5,2.5) {$o_i$};
\foreach \x/\t in {0/{$\cdots$},1/{$g_{i-1}{+}1$},2/{$j_i$},3/{$j_i{+}1$},4/{$g_i$},5/{$g_i{+}1$},6/{$j_{i+1}$},7/{$\cdots$}}
  \node[font=\scriptsize,rotate=90,anchor=west] at (\x+0.5,8.15) {\t};}
\newcommand{\blockrows}{%
\foreach \y/\t in {0/{$\cdots$},1/{$g_{i-1}{+}1$},2/{$j_i$},3/{$j_i{+}1$},4/{$g_i$},5/{$g_i{+}1$},6/{$j_{i+1}$},7/{$\cdots$}}
  \node[font=\scriptsize,anchor=east] at (-0.15,\y+0.5) {\t};}
\newcommand{\blockfillers}{\fill[gray!50] (4,4) rectangle (5,5); \fill[gray!50] (5,4) rectangle (6,5); \fill[gray!50] (5,5) rectangle (6,6);}
\newcommand{\blockframe}{
\draw[black!80,line width=0.7pt] (2,2) rectangle (6,6);}
\newcommand{\fcell}[3]{
\fill[pgA] (#1,#2) rectangle (#1+1,#2+1); \node[white,font=\scriptsize] at (#1+0.5,#2+0.5) {#3};}
\newcommand{\hcell}[3]{
\fill[white] (#1,#2) rectangle (#1+1,#2+1); \draw[pgB,line width=0.9pt] (#1+0.07,#2+0.07) rectangle (#1+0.93,#2+0.93);
\node[pgB!70!black,font=\scriptsize] at (#1+0.5,#2+0.5) {#3};}
\newcommand{\onward}[3]{
\draw[#2,-{Stealth[length=4pt]},line width=1.1pt] (8.15,#1+0.5) -- (9.0,#1+0.5)
  node[pos=0.5,above,font=\scriptsize,inner sep=1.5pt] {#3};}
\begin{minipage}[t]{0.37\textwidth}\centering
\begin{tikzpicture}[x=0.9cm,y=0.9cm]
\gap{2.4} \gap{-0.85}
\hprev \zprev{-0.5} \hnext{S}
\draw[pgB,dashed,line width=1.1pt] (0.9,0) .. controls (1.4,-1.8) and (2.5,-1.8) .. (3.0,0);
\node[font=\scriptsize,pgB,anchor=north,inner sep=1pt] at (1.95,-1.3) {$O_i$};
\draw[pgB!50,dashed,line width=1.1pt] (0.9,0) .. controls (0.3,-1.8) and (-0.65,-1.8) .. (-1.25,0);
\node[font=\scriptsize,pgB!65,anchor=north,inner sep=1pt] at (-0.2,-1.3) {$O_i$};
\vtx{0} \vtx{0.9} \vtx{1.8} \vtx{3.0} \fill[black!40] (-1.25,0) circle (1.5pt);
\node[font=\scriptsize,above left,inner sep=1pt] at (0,0) {$v_{i-1}$};
\node[font=\scriptsize,inner sep=0pt] at (0.9,-0.74) {$v_i$};
\node[font=\scriptsize,below,inner sep=2pt] at (1.8,0) {$v_{i+1}$};
\node[font=\scriptsize,below right,inner sep=1pt] at (3.0,0) {$v_k$};
\node[font=\scriptsize,black!50,above,inner sep=2pt] at (-1.25,0) {$v_k$};
\spinebox{-1.45}{3.2}
\end{tikzpicture}
\end{minipage}\hfill%
\begin{minipage}[t]{0.315\textwidth}\centering
\begin{tikzpicture}[x=0.9cm,y=0.9cm]
\gap{2.4}
\hprev \zprev{-0.5} \hnext{O}
\draw[pgA,line width=1.1pt] (0.9,0) .. controls (1.4,1.8) and (2.5,1.8) .. (3.0,0);
\node[font=\scriptsize,pgA,anchor=south,inner sep=1pt] at (1.95,1.3) {$S_i$};
\vtx{0} \vtx{0.9} \vtx{1.8} \vtx{3.0}
\node[font=\scriptsize,above left,inner sep=1pt] at (0,0) {$v_{i-1}$};
\node[font=\scriptsize,below left,inner sep=1pt] at (0.9,0) {$v_i$};
\node[font=\scriptsize,below right,inner sep=1pt] at (1.8,0) {$v_{i+1}$};
\node[font=\scriptsize,below,inner sep=2pt] at (3.0,0) {$v_k$};
\spinebox{-0.65}{3.2}
\end{tikzpicture}
\end{minipage}\hfill%
\begin{minipage}[t]{0.315\textwidth}\centering
\begin{tikzpicture}[x=0.9cm,y=0.9cm]
\gap{-0.85}
\hprev \zprev{-0.4} \hnext{O}
\draw[pgA,line width=1.1pt] (-1.3,0) .. controls (-0.8,1.8) and (0.4,1.8) .. (0.9,0);
\node[font=\scriptsize,pgA,anchor=south,inner sep=1pt] at (-0.2,1.3) {$S_i$};
\vtx{-1.3} \vtx{0} \vtx{0.9} \vtx{1.8}
\node[font=\scriptsize,below,inner sep=2pt] at (-1.3,0) {$v_k$};
\node[font=\scriptsize,above left,inner sep=1pt] at (0,0) {$v_{i-1}$};
\node[font=\scriptsize,below left,inner sep=1pt] at (0.9,0) {$v_i$};
\node[font=\scriptsize,below right,inner sep=1pt] at (1.8,0) {$v_{i+1}$};
\pagekey{1.35}{2.2}{0.7}
\spinebox{-1.55}{2.25}
\end{tikzpicture}
\end{minipage}\\[6pt]
\begin{minipage}[t]{0.37\textwidth}\centering
\begin{tikzpicture}[x=0.35cm,y=0.35cm]
\blockbase \blockcore \blockrows \blockfillers
\fcell{6}{3}{$S_i$}
\onward{2}{pgB,dashed}{$z_i$}
\draw[pgB!50,dashed,-{Stealth[length=4pt]},line width=1.1pt] (3.5,-0.15) -- (3.5,-1.4)
  node[pos=0.5,right,font=\scriptsize,inner sep=1.5pt,text=pgB!65] {$z_i$};
\blockframe
\end{tikzpicture}\\[2pt]
{\small (a) $S_i=h_i$, $O_i=z_i$; faint: $k<i$}
\end{minipage}\hfill%
\begin{minipage}[t]{0.315\textwidth}\centering
\begin{tikzpicture}[x=0.35cm,y=0.35cm]
\blockbase \blockcore \blockfillers
\hcell{6}{2}{$O_i$}
\onward{3}{pgA}{$z_i$}
\path (0,-1.4); 
\blockframe
\end{tikzpicture}\\[2pt]
{\small (b) $S_i=z_i$, $O_i=h_i$, $k>i$}
\end{minipage}\hfill%
\begin{minipage}[t]{0.315\textwidth}\centering
\begin{tikzpicture}[x=0.35cm,y=0.35cm]
\blockbase \blockanchor \blockcore
\fill[gray!50] (5,4) rectangle (6,5); 
\fill[gray!50] (5,5) rectangle (6,6);
\fcell{4}{0}{$S_i$} \fcell{4}{3}{$S_i$}
\hcell{6}{2}{$O_i$}
\path (0,-1.4); 
\blockframe
\end{tikzpicture}\\[2pt]
{\small (c) as (b), $k<i$}
\end{minipage}
\caption{Pages, roles and cells at a vertex $v_i$, $0<i<n-1$, drawn for $\pi(h_{i-1})=1$. Top: the
edges at $v_i$, with page~$1$ above the line of the vertices (solid, \sw{pgA}) and page~$0$ below
(dashed, \sw{pgB}). Bottom: the block of $v_i$ (framed), with its window lines shaded, the anchor
hatched and the fillers \sw{gray!50}; cells of page~$1$ are filled and those of page~$0$ outlined,
each labeled by its role at $v_i$. The arrow marks the row (and the faint arrow in (a) the column) in which $z_i$ continues toward $v_k$.
In (a), the faint arc and arrow show $z_i=O_i$ when $k<i$.}
\label{fig:naming}\label{fig:block}
\end{figure}

\paragraph{Input graph, pages and roles.}
Let $v_0v_1\cdots v_{n-1}v_0$ be the Hamiltonian cycle of $G$. Its
\emph{cycle edges} are $h_i=v_iv_{i+1}$ for $0\le i\le n-1$ with indices taken modulo $n$. Since $G$ is cubic, the remaining $n/2$ edges form a perfect matching and are called \emph{chords}. We denote by $z_i$ the unique chord incident to $v_i$. Every chord
 lies inside or outside the cycle in the plane; we number the two sides $0$ and $1$ and call the side
  of $z_i$ its \emph{page} $\pi(z_i)\in\{0,1\}$. The \emph{page} of a cycle edge $h_i$
is defined as $\pi(h_i)=1-\pi(z_i)$, so that at every vertex $v_i$ the two edges $h_i$ and $z_i$
lie on different pages.  The three edges incident to $v_i$ are assigned distinct \emph{roles} at
$v_i$ (see Figure~\ref{fig:naming}):
\begin{itemize}
\item $H_i=h_{i-1}$ is the cycle edge entering $v_i$ from $v_{i-1}$;
\item $S_i$ is the edge among $h_i,z_i$ on the \emph{same} page as $H_i$ (so that $\pi(S_i)=\pi(H_i)$);
\item $O_i$ is the edge among $h_i,z_i$ on the \emph{opposite} page to $H_i$ (so that $\pi(O_i)=1-\pi(H_i)$).
\end{itemize}
Every edge of $G$ thus receives a role at each of its two endpoints: each cycle edge $h_i$ has role
$S_i$ or $O_i$ at $v_i$ and role $H_{i+1}$ at $v_{i+1}$, whereas each chord $v_iv_k$ has role $S$ or
$O$ at both $v_i$ and $v_k$. Only the roles matter in Sections~\ref{subsec:construction} and~\ref{subsec:bounds};
the pages are used only for the realization in Section~\ref{subsec:plane}.

\begin{figure}[ht]
\centering
\begin{minipage}[c]{0.27\textwidth}\centering
\begin{tikzpicture}[x=1cm,y=1cm]
\node[circle,fill=black,inner sep=1.2pt,label={[font=\scriptsize]above left:$v_0$}] (v0) at (0,1.3) {};
\node[circle,fill=black,inner sep=1.2pt,label={[font=\scriptsize]above right:$v_1$}] (v1) at (1.3,1.3) {};
\node[circle,fill=black,inner sep=1.2pt,label={[font=\scriptsize]below left:$v_2$}] (v2) at (1.3,0) {};
\node[circle,fill=black,inner sep=1.2pt,label={[font=\scriptsize]below left:$v_3$}] (v3) at (0,0) {};
\draw[pgA,line width=1.1pt] (v0) -- (v1) node[midway,above,font=\scriptsize] {$h_0$};
\draw[pgB,dashed,line width=1.1pt] (v1) -- (v2) node[midway,left,font=\scriptsize] {$h_1$};
\draw[pgA,line width=1.1pt] (v2) -- (v3) node[midway,above,font=\scriptsize] {$h_2$};
\draw[pgB,dashed,line width=1.1pt] (v3) -- (v0) node[midway,left,font=\scriptsize] {$h_3$};
\draw[pgB,dashed,line width=1.1pt] (v0) -- (v2) node[pos=0.3,above right,font=\scriptsize,inner sep=1pt] {$z_0$};
\draw[pgA,line width=1.1pt] (v1) to[out=-40,in=-50,looseness=2.4] node[pos=0.5,below right,font=\scriptsize,inner sep=1pt] {$z_1$} (v3);
\end{tikzpicture}
\end{minipage}\hfill
\begin{minipage}[c]{0.71\textwidth}\centering\input{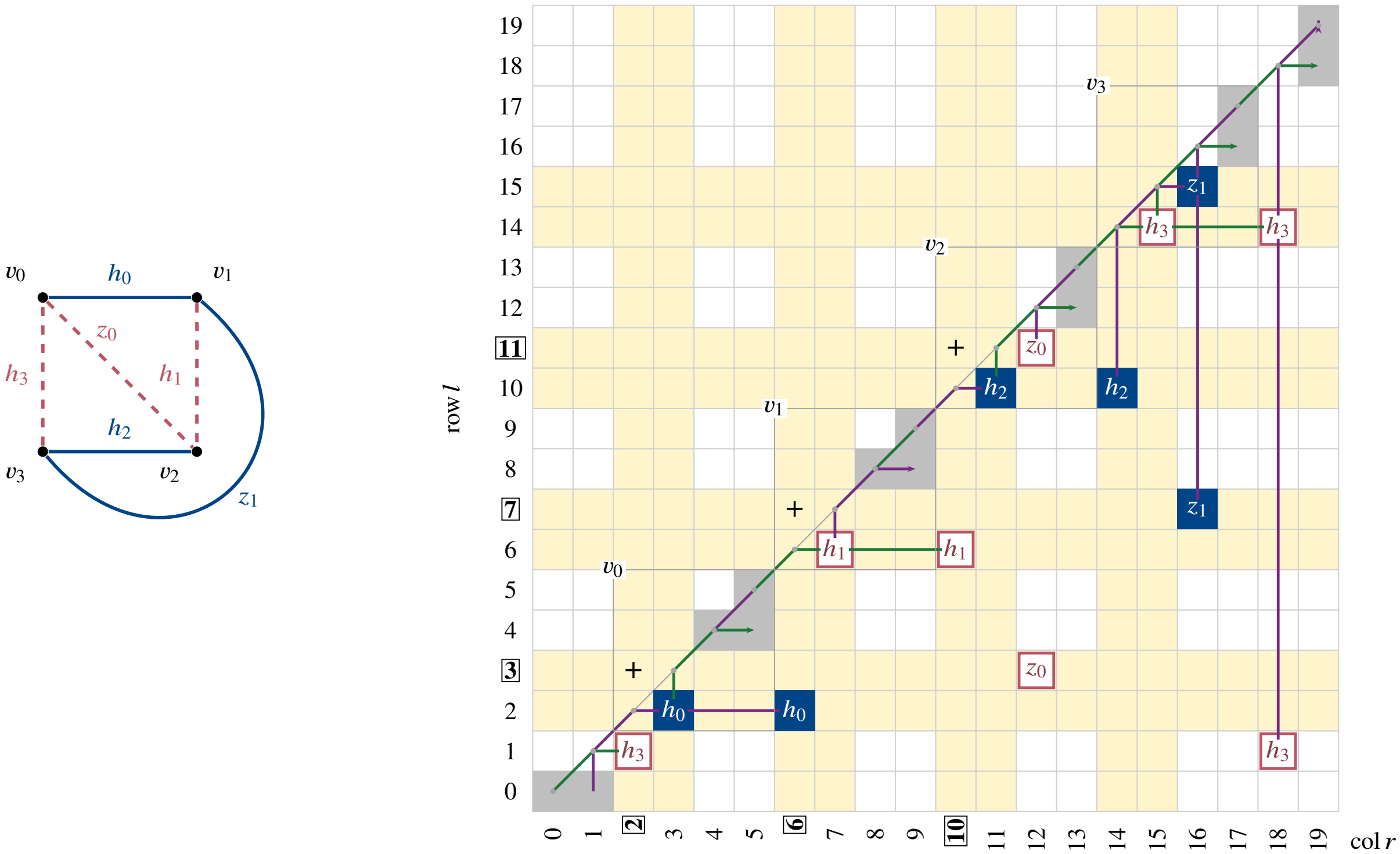}\end{minipage}
\caption{The instance for $K_4$ and its tableau. Left: the cycle $v_0v_1v_2v_3$, with the chord
  $v_0v_2$ on page $0$ (inside, dashed \sw{pgB}) and $v_1v_3$ on page $1$ (outside, solid \sw{pgA});
  at every $v_i$, $H_i=h_{i-1}$, $S_i$ is the chord and $O_i=h_i$. Right: the tableau, $e=20$, $N=28$,
  drawn as in Figure~\ref{fig:block}, with each cell labeled by its edge and the bumps
  of the linear extension discussed at the end of Section~\ref{subsec:bounds}.}
\label{fig:k4}
\end{figure}

\paragraph{Blocks, windows and doors.}
The tableau has $e=4n+4$ levels, $0,\dots,e-1$. For each vertex $v_i$ (for $0\le i\le n-1$), the
\emph{block} of $v_i$ consists of the four consecutive levels $j_i=4i+2$, $j_i+1$, $g_i=4i+4$,
$g_i+1$; the levels $0,1$ and $e-2,e-1$ lie in no block (Figure~\ref{fig:k4}). Along the diagonal
the blocks appear in the cycle order $v_0,\dots,v_{n-1}$, so an edge joining two blocks passes over
the blocks in between. The first two
levels of a block form the \emph{window} of $v_i$: its four lines $\row j_i$, $\row j_i+1$,
$\col j_i$, $\col j_i+1$ are the \emph{window lines} of $v_i$, and its only cell off the diagonal,
$o_i=[j_i,j_i+1]$, is the \emph{door cell} of $v_i$. The \emph{door} of $v_i$ is the potential bump
from $\col j_i$ into $\row j_i+1$, with corner point $(j_i,j_i+1)$; a linear extension or a bump
sequence \emph{closes} the door if it uses neither of these two lines. The levels $g_i$ and $g_i+1$
carry fillers and, at some vertices, an anchor, both defined below.

\paragraph{Edge components.}
Each edge of $G$ is assigned the set of occupied cells given in Table~\ref{tab:cells}, which forms
an unsaturated component of the tableau graph.
\begin{table}[ht]
\centering
\small\setlength{\tabcolsep}{4pt}
\begin{tabular}{@{}llll@{}}
\hline
\textbf{Edge} & \textbf{Roles} & \textbf{Cells} & \textbf{Lines met}\\
\hline
$h_i$ (with & $S_i,H_{i+1}$ & $\cc{[j_i+1,j_{i+1}]}$ & $\row j_i+1,\col j_{i+1}$\\
$i<n-1$)    & $O_i,H_{i+1}$ & $o_i,\,\cc{[j_i,j_{i+1}]}$ & $\col j_i+1,\row j_i,\col j_{i+1}$\\
\hline
$h_{n-1}$ & $H_0,S_{n-1}$ & $\cc{[1,j_0]},\,\cc{[1,e-2]},$ & $\col j_0,\anc{\row 1},\anc{\col e-2},$\\
          &               & $\cc{[j_{n-1}+1,e-2]}$ & $\row j_{n-1}+1$\\
          & $H_0,O_{n-1}$ & $\cc{[1,j_0]},\,\cc{[1,e-2]},$ & $\col j_0,\anc{\row 1},\anc{\col e-2},$\\
          &               & $\cc{[j_{n-1},e-2]},\,o_{n-1}$ & $\row j_{n-1},\col j_{n-1}+1$\\
\hline
$v_iv_k$ (with & $S_i,S_k$ & $\cc{[j_i+1,g_k]},\,[j_k+1,g_k]$ & $\row j_i+1,\anc{\col g_k},\row j_k+1$\\
$i<k$)         & $S_i,O_k$ & $\cc{[j_i+1,j_k+1]},\,o_k$ & $\row j_i+1,\col j_k+1,\row j_k$\\
               & $O_i,S_k$ & $o_i,\,\cc{[j_i,g_k]},\,[j_k+1,g_k]$ & $\col j_i+1,\row j_i,\anc{\col g_k},\row j_k+1$\\
               & $O_i,O_k$ & $o_i,\,\cc{[j_i,j_k+1]},\,o_k$ & $\col j_i+1,\row j_i,\col j_k+1,\row j_k$\\
\hline
\end{tabular}
\medskip
\caption{The cells of each edge, according to the roles at its ends, and
the lines of the tableau it meets. They are sorted along the component, from
the endpoint of smaller index. The connecting cell (for $h_{n-1}$, every cell other than $o_{n-1}$) and the anchors are in bold.
The edge $h_{n-1}$ and the chords (rows 3--8) are drawn in Figure~\ref{fig:edges}.}\label{tab:cells}
\end{table}

Table~\ref{tab:cells} is read as follows. At each endpoint $v_m$, the cycle edge with role $H_m$ meets
the door column $\col j_m$, the edge with role $S_m$ meets the door row $\row j_m+1$, and the edge
with role $O_m$ contains the door cell $o_m=[j_m,j_m+1]$, whose two inner lines (those required
by~(P2) with $q=1$) are exactly the two lines of the door. This is the design principle of the
construction: closing the door of $v_m$ gives $H_m$ and $S_m$ property~(P1) and $O_m$
property~(P2) (Lemma~\ref{lem:door}).

The remaining entries of the table follow from two constraints. First, a cell $[l,r]$ lies in
$\row l$ and $\col r$ with $l\le r$, so an edge leaves the block of its endpoint of smaller index
through a row and enters the block of the other endpoint through a column. Every edge other than
$h_{n-1}$ does so with a single cell, its \emph{connecting cell}, whose row is a window row of the
earlier endpoint and whose column lies in the block of the later one (the cells outside the blocks
in Figure~\ref{fig:block}(a),(b)).

Second, the window of $v_m$ offers one row and one column, the
two lines of the door, and the door cell, which has a row and a column of its own. The cycle edge
$h_{m-1}$ always enters $v_m$ and thus takes the column:
this is role $H_m$. Of the two other edges, the one with role $O_m$ takes the door cell and leaves
through $\row j_m$ or enters through $\col j_m+1$ (Figure~\ref{fig:block}(a),(b)); the one with
role $S_m$ is left with the door row, which suffices when it leaves $v_m$ but not when it is a chord
entering $v_m$ from an earlier vertex. In that case (Figure~\ref{fig:block}(c)) the chord enters
through $\col g_m$, and its \emph{anchor cell} $[j_m+1,g_m]$ ties this column to the door row; we
say that the chord is \emph{anchored at} $g_m$.

Finally, $h_{n-1}=v_{n-1}v_0$ is the one edge that
enters its endpoint of smaller index: it enters $v_0$ through $\col j_0$ like every $H$ edge, but a
cell in $\col j_0$ has its row at a level at most $j_0$, so the edge reaches the block of $v_{n-1}$
by a detour along $\row 1$ and $\col e-2$, outside all blocks (see $h_3$ in Figure~\ref{fig:k4});
it is anchored at $e-2$, and its cell in $\col e-2$ with its row in the block of $v_{n-1}$ is its
anchor cell. The lines $\row 1$, $\col e-2$ and
the columns $\col g_m$ of anchored chords, in bold in Table~\ref{tab:cells}, are the
\emph{anchors}.

\paragraph{Fillers and the interval order $X_G$.}
The \emph{fillers} are the occupied cells $[0,0]$ and $[0,1]$; the cells $[g,g+1]$ and
$[g+1,g+1]$ for each $g\in\{g_0,\dots,g_{n-1},e-2\}$; and the diagonal cell $[g_k,g_k]$ for
each vertex $v_k$ where no chord is anchored at $g_k$. Each filler component contains a
diagonal cell ($[0,0]$ or $[g+1,g+1]$), so every filler component is saturated. 

We define $X_G$ as the interval order on the occupied cells of the edges and fillers.
Figure~\ref{fig:k4} shows the construction for $K_4$. The following proposition shows that the
grid is the canonical tableau of $X_G$ and collects the properties of the construction used in
the rest of the section.

\begin{proposition}\label{prop:structure}
(i) The canonical tableau of $X_G$ has $e=4n+4$ levels and $N = 11n/2+6$ elements (occupied
cells). (ii) For every edge $x$ of $G$, the occupied cells of $x$ form an unsaturated component of
the tableau graph, and all other components are saturated. (iii) Every line met by an edge $x$
other than $h_{n-1}$ is a window line or an anchor column $\col g_m$ of an endpoint $v_m$ of $x$;
besides such lines, $h_{n-1}$ meets $\row 1$ and $\col e-2$. The window lines of $v_i$ are met only
by the three edges at $v_i$.
\end{proposition}

\begin{figure}[htp]
\centering
\begin{minipage}[t]{0.33\textwidth}\centering\begin{tikzpicture}[x=0.24cm,y=0.24cm]
\draw[gray!50] (-0.8999999999999999,0) -- (2.9,0); \draw[gray!50,dotted] (2.9,0) -- (7.199999999999999,0); \draw[gray!50] (7.199999999999999,0) -- (11.0,0);
\draw[gray!60,line width=0.8pt] (-0.30000000000000004,0) .. controls (-0.14400000000000004,-0.8645) and (0.844,-0.8645) .. (1.0,0);
\draw[gray!70,fill=white] (-0.30000000000000004,0) circle (0.11);
\node[font=\scriptsize,gray,anchor=east] at (-0.42000000000000004,-0.45) {$h_{i-1}$};
\draw[gray!60,line width=0.8pt] (1.0,0) .. controls (1.156,-0.8645) and (2.1439999999999997,-0.8645) .. (2.3,0);
\draw[gray!70,fill=white] (2.3,0) circle (0.11);
\node[font=\scriptsize,gray,anchor=west] at (2.42,-0.45) {$h_i$};
\draw[gray!60,line width=0.8pt] (7.8,0) .. controls (7.9559999999999995,-0.8645) and (8.943999999999999,-0.8645) .. (9.1,0);
\draw[gray!70,fill=white] (7.8,0) circle (0.11);
\node[font=\scriptsize,gray,anchor=east] at (7.68,-0.45) {$h_{k-1}$};
\draw[gray!60,line width=0.8pt] (9.1,0) .. controls (9.256,-0.8645) and (10.244,-0.8645) .. (10.4,0);
\draw[gray!70,fill=white] (10.4,0) circle (0.11);
\node[font=\scriptsize,gray,anchor=west] at (10.52,-0.45) {$h_k$};
\draw[pgA,line width=1.4pt] (1.0,0) .. controls (1.972,3.192) and (8.128,3.192) .. (9.1,0);
\node[font=\scriptsize,pgA,anchor=south] at (2.3,2.55) {$O_i$};
\node[font=\scriptsize,pgA,anchor=south] at (7.8,2.55) {$O_k$};
\fill (1.0,0) circle (0.13); \node[font=\scriptsize] at (1.0,-0.75) {$v_i$};
\fill (9.1,0) circle (0.13); \node[font=\scriptsize] at (9.1,-0.75) {$v_k$};
\end{tikzpicture}\\[1pt]
\begin{tikzpicture}[x=0.34cm,y=0.34cm]
\fill[winfill] (0,0) rectangle (1,9); \fill[winfill] (0,0) rectangle (9,1);
\fill[winfill] (1,0) rectangle (2,9); \fill[winfill] (0,1) rectangle (9,2);
\fill[winfill] (5,0) rectangle (6,9); \fill[winfill] (0,5) rectangle (9,6);
\fill[winfill] (6,0) rectangle (7,9); \fill[winfill] (0,6) rectangle (9,7);
\draw[gray!35,line width=0.4pt] (0,0) grid[step=1] (9,9);
\draw[gray!70] (0,0) -- (9,9);
\fill[pgA] (1,0) rectangle (2,1);
\node[white,font=\scriptsize,inner sep=0pt] at (1.5,0.5) {$o_i$};
\fill[pgA] (6,0) rectangle (7,1);
\fill[pgA] (6,5) rectangle (7,6);
\node[white,font=\scriptsize,inner sep=0pt] at (6.5,5.5) {$o_k$};
\node[font=\scriptsize,anchor=east] at (-0.1,0.5) {$j_i$};
\node[font=\scriptsize,anchor=east] at (-0.1,1.5) {$j_i{+}1$};
\node[font=\scriptsize,anchor=east] at (-0.1,2.5) {$g_i$};
\node[font=\scriptsize,anchor=east] at (-0.1,3.5) {$g_i{+}1$};
\node[font=\scriptsize,anchor=east] at (-0.1,4.5) {$\cdots$};
\node[font=\scriptsize,anchor=east] at (-0.1,5.5) {$j_k$};
\node[font=\scriptsize,anchor=east] at (-0.1,6.5) {$j_k{+}1$};
\node[font=\scriptsize,anchor=east] at (-0.1,7.5) {$g_k$};
\node[font=\scriptsize,anchor=east] at (-0.1,8.5) {$g_k{+}1$};
\end{tikzpicture}\\[1pt]
{\small (a) chord, $O_i$, $O_k$}\end{minipage}\hfill%
\begin{minipage}[t]{0.33\textwidth}\centering\begin{tikzpicture}[x=0.24cm,y=0.24cm]
\draw[gray!50] (-0.8999999999999999,0) -- (2.9,0); \draw[gray!50,dotted] (2.9,0) -- (7.199999999999999,0); \draw[gray!50] (7.199999999999999,0) -- (11.0,0);
\draw[gray!60,line width=0.8pt] (-0.30000000000000004,0) .. controls (-0.14400000000000004,-0.8645) and (0.844,-0.8645) .. (1.0,0);
\draw[gray!70,fill=white] (-0.30000000000000004,0) circle (0.11);
\node[font=\scriptsize,gray,anchor=east] at (-0.42000000000000004,-0.45) {$h_{i-1}$};
\draw[gray!60,line width=0.8pt] (1.0,0) .. controls (1.156,-0.8645) and (2.1439999999999997,-0.8645) .. (2.3,0);
\draw[gray!70,fill=white] (2.3,0) circle (0.11);
\node[font=\scriptsize,gray,anchor=west] at (2.42,-0.45) {$h_i$};
\draw[gray!60,line width=0.8pt] (7.8,0) .. controls (7.9559999999999995,0.8645) and (8.943999999999999,0.8645) .. (9.1,0);
\draw[gray!70,fill=white] (7.8,0) circle (0.11);
\node[font=\scriptsize,gray,anchor=east] at (7.68,0.45) {$h_{k-1}$};
\draw[gray!60,line width=0.8pt] (9.1,0) .. controls (9.256,-0.8645) and (10.244,-0.8645) .. (10.4,0);
\draw[gray!70,fill=white] (10.4,0) circle (0.11);
\node[font=\scriptsize,gray,anchor=west] at (10.52,-0.45) {$h_k$};
\draw[pgA,line width=1.4pt] (1.0,0) .. controls (1.972,3.192) and (8.128,3.192) .. (9.1,0);
\node[font=\scriptsize,pgA,anchor=south] at (2.3,2.55) {$O_i$};
\node[font=\scriptsize,pgA,anchor=south] at (7.8,2.55) {$S_k$};
\fill (1.0,0) circle (0.13); \node[font=\scriptsize] at (1.0,-0.75) {$v_i$};
\fill (9.1,0) circle (0.13); \node[font=\scriptsize] at (9.1,-0.75) {$v_k$};
\end{tikzpicture}\\[1pt]
\begin{tikzpicture}[x=0.34cm,y=0.34cm]
\fill[winfill] (0,0) rectangle (1,9); \fill[winfill] (0,0) rectangle (9,1);
\fill[winfill] (1,0) rectangle (2,9); \fill[winfill] (0,1) rectangle (9,2);
\fill[winfill] (5,0) rectangle (6,9); \fill[winfill] (0,5) rectangle (9,6);
\fill[winfill] (6,0) rectangle (7,9); \fill[winfill] (0,6) rectangle (9,7);
\fill[ancfill] (7,0) rectangle (8,9); \fill[pattern=north east lines,pattern color=orange!75!black] (7,0) rectangle (8,9);
\draw[gray!35,line width=0.4pt] (0,0) grid[step=1] (9,9);
\draw[gray!70] (0,0) -- (9,9);
\fill[pgA] (7,0) rectangle (8,1);
\fill[pgA] (1,0) rectangle (2,1);
\node[white,font=\scriptsize,inner sep=0pt] at (1.5,0.5) {$o_i$};
\fill[pgA] (7,6) rectangle (8,7);
\node[font=\scriptsize,anchor=east] at (-0.1,0.5) {$j_i$};
\node[font=\scriptsize,anchor=east] at (-0.1,1.5) {$j_i{+}1$};
\node[font=\scriptsize,anchor=east] at (-0.1,2.5) {$g_i$};
\node[font=\scriptsize,anchor=east] at (-0.1,3.5) {$g_i{+}1$};
\node[font=\scriptsize,anchor=east] at (-0.1,4.5) {$\cdots$};
\node[font=\scriptsize,anchor=east] at (-0.1,5.5) {$j_k$};
\node[font=\scriptsize,anchor=east] at (-0.1,6.5) {$j_k{+}1$};
\node[font=\scriptsize,anchor=east] at (-0.1,7.5) {$g_k$};
\node[font=\scriptsize,anchor=east] at (-0.1,8.5) {$g_k{+}1$};
\end{tikzpicture}\\[1pt]
{\small (b) chord, $O_i$, $S_k$}\end{minipage}\hfill%
\begin{minipage}[t]{0.33\textwidth}\centering\begin{tikzpicture}[x=0.24cm,y=0.24cm]
\draw[gray!50] (-0.8999999999999999,0) -- (2.9,0); \draw[gray!50,dotted] (2.9,0) -- (7.199999999999999,0); \draw[gray!50] (7.199999999999999,0) -- (11.0,0);
\draw[gray!60,line width=0.8pt] (-0.30000000000000004,0) .. controls (-0.14400000000000004,0.8645) and (0.844,0.8645) .. (1.0,0);
\draw[gray!70,fill=white] (-0.30000000000000004,0) circle (0.11);
\node[font=\scriptsize,gray,anchor=east] at (-0.42000000000000004,0.45) {$h_{i-1}$};
\draw[gray!60,line width=0.8pt] (1.0,0) .. controls (1.156,-0.8645) and (2.1439999999999997,-0.8645) .. (2.3,0);
\draw[gray!70,fill=white] (2.3,0) circle (0.11);
\node[font=\scriptsize,gray,anchor=west] at (2.42,-0.45) {$h_i$};
\draw[gray!60,line width=0.8pt] (7.8,0) .. controls (7.9559999999999995,-0.8645) and (8.943999999999999,-0.8645) .. (9.1,0);
\draw[gray!70,fill=white] (7.8,0) circle (0.11);
\node[font=\scriptsize,gray,anchor=east] at (7.68,-0.45) {$h_{k-1}$};
\draw[gray!60,line width=0.8pt] (9.1,0) .. controls (9.256,-0.8645) and (10.244,-0.8645) .. (10.4,0);
\draw[gray!70,fill=white] (10.4,0) circle (0.11);
\node[font=\scriptsize,gray,anchor=west] at (10.52,-0.45) {$h_k$};
\draw[pgA,line width=1.4pt] (1.0,0) .. controls (1.972,3.192) and (8.128,3.192) .. (9.1,0);
\node[font=\scriptsize,pgA,anchor=south] at (2.3,2.55) {$S_i$};
\node[font=\scriptsize,pgA,anchor=south] at (7.8,2.55) {$O_k$};
\fill (1.0,0) circle (0.13); \node[font=\scriptsize] at (1.0,-0.75) {$v_i$};
\fill (9.1,0) circle (0.13); \node[font=\scriptsize] at (9.1,-0.75) {$v_k$};
\end{tikzpicture}\\[1pt]
\begin{tikzpicture}[x=0.34cm,y=0.34cm]
\fill[winfill] (0,0) rectangle (1,9); \fill[winfill] (0,0) rectangle (9,1);
\fill[winfill] (1,0) rectangle (2,9); \fill[winfill] (0,1) rectangle (9,2);
\fill[winfill] (5,0) rectangle (6,9); \fill[winfill] (0,5) rectangle (9,6);
\fill[winfill] (6,0) rectangle (7,9); \fill[winfill] (0,6) rectangle (9,7);
\draw[gray!35,line width=0.4pt] (0,0) grid[step=1] (9,9);
\draw[gray!70] (0,0) -- (9,9);
\fill[pgA] (6,1) rectangle (7,2);
\fill[pgA] (6,5) rectangle (7,6);
\node[white,font=\scriptsize,inner sep=0pt] at (6.5,5.5) {$o_k$};
\node[font=\scriptsize,anchor=east] at (-0.1,0.5) {$j_i$};
\node[font=\scriptsize,anchor=east] at (-0.1,1.5) {$j_i{+}1$};
\node[font=\scriptsize,anchor=east] at (-0.1,2.5) {$g_i$};
\node[font=\scriptsize,anchor=east] at (-0.1,3.5) {$g_i{+}1$};
\node[font=\scriptsize,anchor=east] at (-0.1,4.5) {$\cdots$};
\node[font=\scriptsize,anchor=east] at (-0.1,5.5) {$j_k$};
\node[font=\scriptsize,anchor=east] at (-0.1,6.5) {$j_k{+}1$};
\node[font=\scriptsize,anchor=east] at (-0.1,7.5) {$g_k$};
\node[font=\scriptsize,anchor=east] at (-0.1,8.5) {$g_k{+}1$};
\end{tikzpicture}\\[1pt]
{\small (c) chord, $S_i$, $O_k$}\end{minipage}\\[8pt]
\begin{minipage}[t]{0.33\textwidth}\centering\begin{tikzpicture}[x=0.24cm,y=0.24cm]
\draw[gray!50] (-0.8999999999999999,0) -- (2.9,0); \draw[gray!50,dotted] (2.9,0) -- (7.199999999999999,0); \draw[gray!50] (7.199999999999999,0) -- (11.0,0);
\draw[gray!60,line width=0.8pt] (-0.30000000000000004,0) .. controls (-0.14400000000000004,0.8645) and (0.844,0.8645) .. (1.0,0);
\draw[gray!70,fill=white] (-0.30000000000000004,0) circle (0.11);
\node[font=\scriptsize,gray,anchor=east] at (-0.42000000000000004,0.45) {$h_{i-1}$};
\draw[gray!60,line width=0.8pt] (1.0,0) .. controls (1.156,-0.8645) and (2.1439999999999997,-0.8645) .. (2.3,0);
\draw[gray!70,fill=white] (2.3,0) circle (0.11);
\node[font=\scriptsize,gray,anchor=west] at (2.42,-0.45) {$h_i$};
\draw[gray!60,line width=0.8pt] (7.8,0) .. controls (7.9559999999999995,0.8645) and (8.943999999999999,0.8645) .. (9.1,0);
\draw[gray!70,fill=white] (7.8,0) circle (0.11);
\node[font=\scriptsize,gray,anchor=east] at (7.68,0.45) {$h_{k-1}$};
\draw[gray!60,line width=0.8pt] (9.1,0) .. controls (9.256,-0.8645) and (10.244,-0.8645) .. (10.4,0);
\draw[gray!70,fill=white] (10.4,0) circle (0.11);
\node[font=\scriptsize,gray,anchor=west] at (10.52,-0.45) {$h_k$};
\draw[pgA,line width=1.4pt] (1.0,0) .. controls (1.972,3.192) and (8.128,3.192) .. (9.1,0);
\node[font=\scriptsize,pgA,anchor=south] at (2.3,2.55) {$S_i$};
\node[font=\scriptsize,pgA,anchor=south] at (7.8,2.55) {$S_k$};
\fill (1.0,0) circle (0.13); \node[font=\scriptsize] at (1.0,-0.75) {$v_i$};
\fill (9.1,0) circle (0.13); \node[font=\scriptsize] at (9.1,-0.75) {$v_k$};
\end{tikzpicture}\\[1pt]
\begin{tikzpicture}[x=0.34cm,y=0.34cm]
\fill[winfill] (0,0) rectangle (1,9); \fill[winfill] (0,0) rectangle (9,1);
\fill[winfill] (1,0) rectangle (2,9); \fill[winfill] (0,1) rectangle (9,2);
\fill[winfill] (5,0) rectangle (6,9); \fill[winfill] (0,5) rectangle (9,6);
\fill[winfill] (6,0) rectangle (7,9); \fill[winfill] (0,6) rectangle (9,7);
\fill[ancfill] (7,0) rectangle (8,9); \fill[pattern=north east lines,pattern color=orange!75!black] (7,0) rectangle (8,9);
\draw[gray!35,line width=0.4pt] (0,0) grid[step=1] (9,9);
\draw[gray!70] (0,0) -- (9,9);
\fill[pgA] (7,1) rectangle (8,2);
\fill[pgA] (7,6) rectangle (8,7);
\node[font=\scriptsize,anchor=east] at (-0.1,0.5) {$j_i$};
\node[font=\scriptsize,anchor=east] at (-0.1,1.5) {$j_i{+}1$};
\node[font=\scriptsize,anchor=east] at (-0.1,2.5) {$g_i$};
\node[font=\scriptsize,anchor=east] at (-0.1,3.5) {$g_i{+}1$};
\node[font=\scriptsize,anchor=east] at (-0.1,4.5) {$\cdots$};
\node[font=\scriptsize,anchor=east] at (-0.1,5.5) {$j_k$};
\node[font=\scriptsize,anchor=east] at (-0.1,6.5) {$j_k{+}1$};
\node[font=\scriptsize,anchor=east] at (-0.1,7.5) {$g_k$};
\node[font=\scriptsize,anchor=east] at (-0.1,8.5) {$g_k{+}1$};
\end{tikzpicture}\\[1pt]
{\small (d) chord, $S_i$, $S_k$}\end{minipage}\hfill%
\begin{minipage}[t]{0.33\textwidth}\centering\begin{tikzpicture}[x=0.24cm,y=0.24cm]
\draw[gray!50] (-0.8999999999999999,0) -- (2.9,0); \draw[gray!50,dotted] (2.9,0) -- (7.199999999999999,0); \draw[gray!50] (7.199999999999999,0) -- (11.0,0);
\draw[gray!60,line width=0.8pt] (1.0,0) .. controls (1.156,-0.8645) and (2.1439999999999997,-0.8645) .. (2.3,0);
\draw[gray!70,fill=white] (2.3,0) circle (0.11);
\node[font=\scriptsize,gray,anchor=west] at (2.42,-0.45) {$h_0$};
\draw[gray!60,line width=0.8pt] (7.8,0) .. controls (7.9559999999999995,0.8645) and (8.943999999999999,0.8645) .. (9.1,0);
\draw[gray!70,fill=white] (7.8,0) circle (0.11);
\node[font=\scriptsize,gray,anchor=east] at (7.68,0.45) {$h_{n-2}$};
\draw[pgA,line width=1.4pt] (1.0,0) .. controls (1.972,3.192) and (8.128,3.192) .. (9.1,0);
\node[font=\scriptsize,pgA,anchor=south] at (2.3,2.55) {$H_0$};
\node[font=\scriptsize,pgA,anchor=south] at (7.8,2.55) {$S_{n-1}$};
\fill (1.0,0) circle (0.13); \node[font=\scriptsize] at (1.0,-0.75) {$v_0$};
\fill (9.1,0) circle (0.13); \node[font=\scriptsize] at (9.1,-0.75) {$v_{n-1}$};
\end{tikzpicture}\\[1pt]
\begin{tikzpicture}[x=0.34cm,y=0.34cm]
\fill[winfill] (1,0) rectangle (2,8); \fill[winfill] (0,1) rectangle (8,2);
\fill[winfill] (2,0) rectangle (3,8); \fill[winfill] (0,2) rectangle (8,3);
\fill[winfill] (4,0) rectangle (5,8); \fill[winfill] (0,4) rectangle (8,5);
\fill[winfill] (5,0) rectangle (6,8); \fill[winfill] (0,5) rectangle (8,6);
\fill[ancfill] (0,0) rectangle (8,1); \fill[pattern=north east lines,pattern color=orange!75!black] (0,0) rectangle (8,1);
\fill[ancfill] (7,0) rectangle (8,8); \fill[pattern=north east lines,pattern color=orange!75!black] (7,0) rectangle (8,8);
\draw[gray!35,line width=0.4pt] (0,0) grid[step=1] (8,8);
\draw[gray!70] (0,0) -- (8,8);
\fill[pgA] (7,0) rectangle (8,1);
\fill[pgA] (1,0) rectangle (2,1);
\fill[pgA] (7,5) rectangle (8,6);
\node[font=\scriptsize,anchor=east] at (-0.1,0.5) {$1$};
\node[font=\scriptsize,anchor=east] at (-0.1,1.5) {$j_0$};
\node[font=\scriptsize,anchor=east] at (-0.1,2.5) {$j_0{+}1$};
\node[font=\scriptsize,anchor=east] at (-0.1,3.5) {$\cdots$};
\node[font=\scriptsize,anchor=east] at (-0.1,4.5) {$j_{n{-}1}$};
\node[font=\scriptsize,anchor=east] at (-0.1,5.5) {$j_{n{-}1}{+}1$};
\node[font=\scriptsize,anchor=east] at (-0.1,6.5) {$\cdots$};
\node[font=\scriptsize,anchor=east] at (-0.1,7.5) {$e{-}2$};
\end{tikzpicture}\\[1pt]
{\small (e) $h_{n-1}$, $H_0$, $S_{n-1}$}\end{minipage}\hfill%
\begin{minipage}[t]{0.33\textwidth}\centering\begin{tikzpicture}[x=0.24cm,y=0.24cm]
\draw[gray!50] (-0.8999999999999999,0) -- (2.9,0); \draw[gray!50,dotted] (2.9,0) -- (7.199999999999999,0); \draw[gray!50] (7.199999999999999,0) -- (11.0,0);
\draw[gray!60,line width=0.8pt] (1.0,0) .. controls (1.156,-0.8645) and (2.1439999999999997,-0.8645) .. (2.3,0);
\draw[gray!70,fill=white] (2.3,0) circle (0.11);
\node[font=\scriptsize,gray,anchor=west] at (2.42,-0.45) {$h_0$};
\draw[gray!60,line width=0.8pt] (7.8,0) .. controls (7.9559999999999995,-0.8645) and (8.943999999999999,-0.8645) .. (9.1,0);
\draw[gray!70,fill=white] (7.8,0) circle (0.11);
\node[font=\scriptsize,gray,anchor=east] at (7.68,-0.45) {$h_{n-2}$};
\draw[pgA,line width=1.4pt] (1.0,0) .. controls (1.972,3.192) and (8.128,3.192) .. (9.1,0);
\node[font=\scriptsize,pgA,anchor=south] at (2.3,2.55) {$H_0$};
\node[font=\scriptsize,pgA,anchor=south] at (7.8,2.55) {$O_{n-1}$};
\fill (1.0,0) circle (0.13); \node[font=\scriptsize] at (1.0,-0.75) {$v_0$};
\fill (9.1,0) circle (0.13); \node[font=\scriptsize] at (9.1,-0.75) {$v_{n-1}$};
\end{tikzpicture}\\[1pt]
\begin{tikzpicture}[x=0.34cm,y=0.34cm]
\fill[winfill] (1,0) rectangle (2,8); \fill[winfill] (0,1) rectangle (8,2);
\fill[winfill] (2,0) rectangle (3,8); \fill[winfill] (0,2) rectangle (8,3);
\fill[winfill] (4,0) rectangle (5,8); \fill[winfill] (0,4) rectangle (8,5);
\fill[winfill] (5,0) rectangle (6,8); \fill[winfill] (0,5) rectangle (8,6);
\fill[ancfill] (0,0) rectangle (8,1); \fill[pattern=north east lines,pattern color=orange!75!black] (0,0) rectangle (8,1);
\fill[ancfill] (7,0) rectangle (8,8); \fill[pattern=north east lines,pattern color=orange!75!black] (7,0) rectangle (8,8);
\draw[gray!35,line width=0.4pt] (0,0) grid[step=1] (8,8);
\draw[gray!70] (0,0) -- (8,8);
\fill[pgA] (7,0) rectangle (8,1);
\fill[pgA] (1,0) rectangle (2,1);
\fill[pgA] (7,4) rectangle (8,5);
\fill[pgA] (5,4) rectangle (6,5);
\node[white,font=\scriptsize,inner sep=0pt] at (5.5,4.5) {\scalebox{0.7}{$o_{n-1}$}};
\node[font=\scriptsize,anchor=east] at (-0.1,0.5) {$1$};
\node[font=\scriptsize,anchor=east] at (-0.1,1.5) {$j_0$};
\node[font=\scriptsize,anchor=east] at (-0.1,2.5) {$j_0{+}1$};
\node[font=\scriptsize,anchor=east] at (-0.1,3.5) {$\cdots$};
\node[font=\scriptsize,anchor=east] at (-0.1,4.5) {$j_{n{-}1}$};
\node[font=\scriptsize,anchor=east] at (-0.1,5.5) {$j_{n{-}1}{+}1$};
\node[font=\scriptsize,anchor=east] at (-0.1,6.5) {$\cdots$};
\node[font=\scriptsize,anchor=east] at (-0.1,7.5) {$e{-}2$};
\end{tikzpicture}\\[1pt]
{\small (f) $h_{n-1}$, $H_0$, $O_{n-1}$}\end{minipage}
\caption{The cells of the chords and $h_{n-1}$ (rows~3--8 of Table~\ref{tab:cells}), each drawn below
the edge in the rows and columns of the blocks of its ends; the levels are listed on the left, and
$\dots$ marks omitted levels. All cells are drawn filled, whatever their page; window lines are
shaded, anchors hatched and door cells labeled, and the roles of the edge at its ends are written
above it. (a)--(d) A chord $v_iv_k$ with $i<k$. (e), (f) The edge $h_{n-1}$.}
\label{fig:edges}
\end{figure}
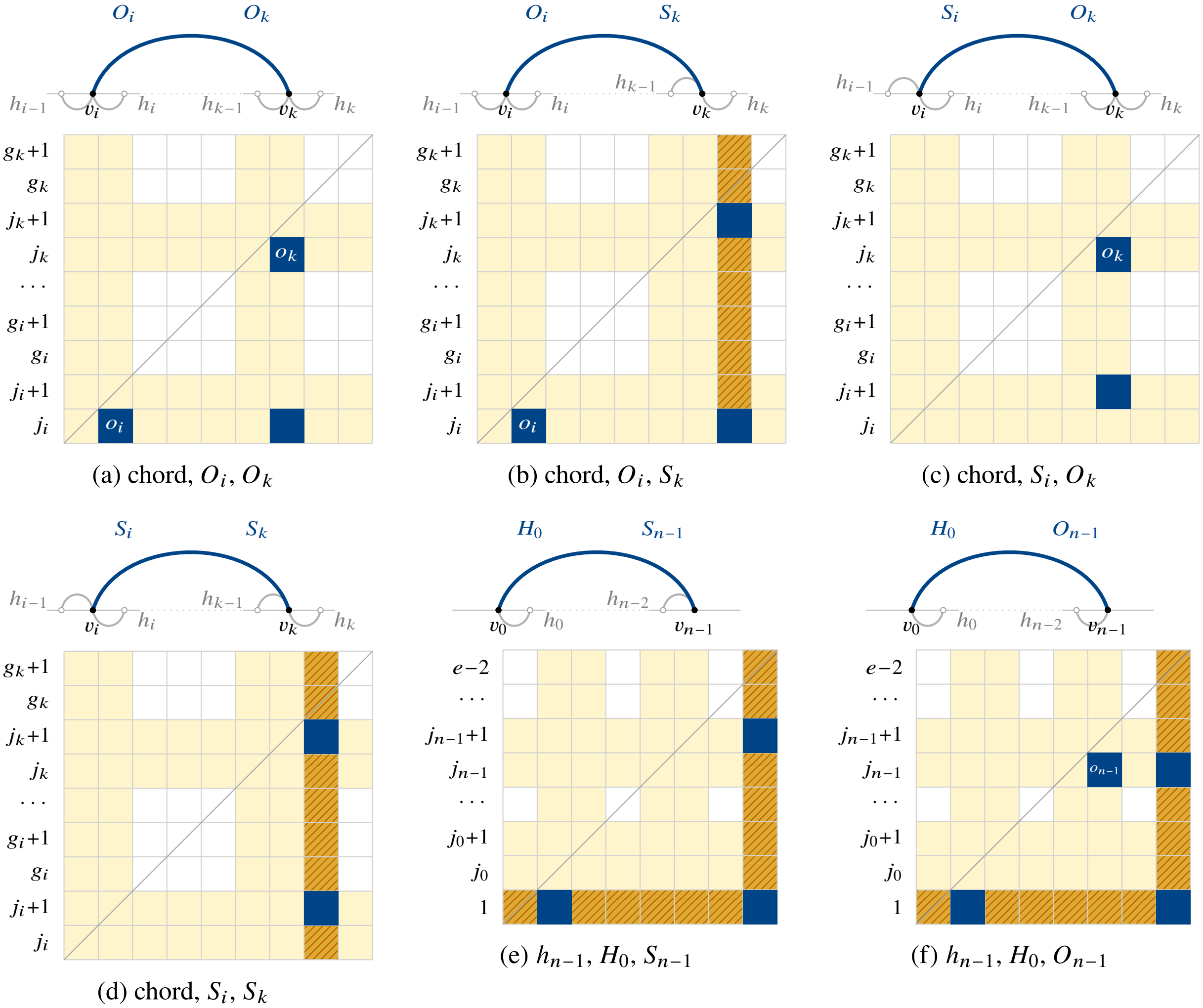

\begin{proof}
We begin with the lines, which give~(iii). By the last column of Table~\ref{tab:cells}, every line
met by an edge is a window line or an anchor column of one of its endpoints, apart from $\row 1$
and $\col e-2$ for $h_{n-1}$. Moreover, the window lines of each vertex $v_i$ are met only by the
three edges at $v_i$: $\col j_i$ by $H_i$, $\row j_i+1$ by $S_i$, and $\row j_i$ and $\col j_i+1$
by $O_i$. This proves~(iii). Each anchor is met by a single edge: $\row 1$ and $\col e-2$ only by
$h_{n-1}$, and $\col g_k$ only by the chord at $v_k$ when that chord is anchored at $g_k$, that is,
when it has role $S_k$ and its other endpoint has a smaller index. The fillers occupy $\row 0$,
$\col 0$ and $\col 1$, the lines $\row g$, $\row g+1$ and $\col g+1$ for each
$g\in\{g_0,\dots,g_{n-1},e-2\}$, and $\col g_k$ whenever no chord is anchored at $g_k$. In the
block of $v_i$, the four window lines are thus met by the edges at $v_i$, $\col g_i$ by an anchored
chord or the filler $[g_i,g_i]$, and $\row g_i$, $\row g_i+1$ and $\col g_i+1$ by fillers; outside
the blocks, $\row 1$ and $\col e-2$ are met by $h_{n-1}$ and the six remaining lines by fillers.
Therefore, every row and every column of the grid contains an occupied cell, all occupied cells are
distinct, and no line is shared by two edges or by an edge and a filler.

\emph{(i)} Every cell $[l,r]$ satisfies $0\le l\le r\le e-1$, and every row and column is
occupied, so the grid is the canonical tableau of $X_G$ with $e=4n+4$ levels
(Section~\ref{sec:tableau}). We count the occupied cells. The $3n/2-1$ edges other than
$h_{n-1}$ have one connecting cell each, the $n$ vertices have one door cell each, and $h_{n-1}$
has the two cells $[1,j_0]$ and $[1,e-2]$. The remaining cells are the anchor cells and the
fillers: for each of the $n+1$ levels $g\in\{g_0,\dots,g_{n-1},e-2\}$, the three cells $[g,g+1]$,
$[g+1,g+1]$ and, in $\col g$, either the anchor cell of the edge anchored at $g$ or the filler
$[g,g]$; and the two fillers $[0,0]$ and $[0,1]$. In total,
$N=(3n/2-1)+n+2+3(n+1)+2=11n/2+6$.

\emph{(ii)} For each edge $x$, Table~\ref{tab:cells} lists its cells in the order of a path in
which consecutive cells share a row or a column (Figure~\ref{fig:edges} draws these paths for the
chords and $h_{n-1}$), and by the first paragraph no other occupied cell lies in a line met by
$x$. Hence the cells of $x$ form a connected component of the tableau graph, and this component is
a path, hence a tree. It contains no diagonal cell, no cell in $\row 0$ or $\col e-1$ (all its
lines have indices between $1$ and $e-2$), and no multiply occupied cell, so it is unsaturated.
Every other component consists of fillers and contains $[0,0]$ or a diagonal cell $[g+1,g+1]$, so
it is saturated.
\end{proof}

\subsection{Vertex covers and jump number}\label{subsec:bounds}

We now determine the jump number of $X_G$ by proving matching lower and upper bounds in terms of
$\VC(G)$.

\paragraph{The lower bound.}
Every edge forces an unused line in the blocks of its endpoints (Lemma~\ref{lem:p1p2} with
Proposition~\ref{prop:structure}(iii)); if this line is a column, the pairing of
Lemma~\ref{lem:pairing} gives an unused adjacent row in the same block. Since the blocks of distinct
vertices are disjoint, charging each unused row to the vertex of its block produces a vertex cover.

\begin{theorem}\label{thm:lower}
Every linear extension of $X_G$ leaves at least $\VC(G)$ rows other than $\row 0$ unused. Hence
$J(X_G)\ge N-e+\VC(G) = 3n/2 + 2 + \VC(G)$.
\end{theorem}

\begin{proof} 
 Let $L$ be a linear extension of $X_G$.  Call $v_i$ the \emph{owner} of the four levels of its block, and $v_{n-1}$ the owner of the levels
$1$, $e-2$ and $e-1$ ($\row 0$ is always unused and is not counted in $\Urow(L)$). 
Let $W$ be the set of owners of the
rows in $\Urow(L)$. Then $|W|\le|\Urow(L)|$, so by Lemma~\ref{lem:count} it suffices to show that $W$
is a vertex cover. By Proposition~\ref{prop:structure}(iii) and the choice of $v_{n-1}$ as the owner of the levels
$1$ and $e-2$, every line met by an edge $x$ lies at a level owned by an endpoint of $x$. If this
line is a column $\col r$, the level $r+1$ has the same owner, since $g_m=j_m+2$ and $v_{n-1}$ also
owns $e-1$. Let $x$ be an edge. By Proposition~\ref{prop:structure}(ii) and Lemma~\ref{lem:p1p2},
the component of $x$ has (P1) or (P2) with respect to $L$. If $x$ meets an unused row, its owner is
an endpoint of $x$. If $x$ meets an unused column $\col r$, Lemma~\ref{lem:pairing} pairs it with an
unused row, $\row r$ or $\row r+1$, owned by an endpoint of $x$. If $x$ has (P2) through a cell
$[l,r]$ with $l<r$, then $\row r$ is unused and $x$ meets $\col r$, so $\row r$ is owned by an
endpoint of $x$. In every case an endpoint of $x$ owns an unused row and so lies in $W$.
\end{proof}

The proof is constructive: from a linear extension with $N-e+c$ jumps, the owners of its unused
rows form a vertex cover of size at most $c$, computable in linear time (Figure~\ref{fig:k4}).

\paragraph{The upper bound.}
The set $T^+=\{(k-1,k):1\le k\le e-1\}$ is a bump sequence, with a bump from $\col k-1$ into
$\row k$ at every level. It uses every line
except $\row 0$ and $\col e-1$, and its pairs $(j_i,j_i+1)$ are all the doors. For $W\subseteq V(G)$,
let $T_W$ be $T^+$ without the doors of the vertices in $W$. A subset of a bump sequence is a bump
sequence, so $T_W$ is a bump sequence of size $e-1-|W|$; it closes exactly the doors of $W$, and
the lines it leaves unused, besides $\row 0$ and $\col e-1$, are the lines of these doors.
The design principle of Section~\ref{subsec:construction} gives the following lemma.

\begin{lemma}\label{lem:door}
If a bump sequence closes the door of $v_i$, then the three edges at $v_i$ have property~(P1)
or~(P2) with respect to it.
\end{lemma}

\begin{proof}
Both $\col j_i$ and $\row j_i+1$ are unused. By Table~\ref{tab:cells}, $H_i$ meets $\col j_i$ and
$S_i$ meets $\row j_i+1$, so both have~(P1); and $O_i$ contains $o_i=[j_i,j_i+1]$, whose inner
lines for $q=1$ are precisely these two lines, so $O_i$ has~(P2).
\end{proof}

\begin{theorem}\label{thm:upper}
For every vertex cover $W$ of $G$, the poset $X_G$ has a linear extension with at least $e-1-|W|$
bumps. Hence $J(X_G)\le N-e+\VC(G) = 3n/2 + 2 + \VC(G)$.
\end{theorem}

\begin{proof}
$T_W$ closes the door of every vertex of $W$. Since $W$ is a vertex cover, every edge has an
endpoint in $W$ and therefore property~(P1) or~(P2) with respect to $T_W$ by Lemma~\ref{lem:door};
by Proposition~\ref{prop:structure}(ii), the edges are all the unsaturated components.
Lemma~\ref{fact:realize} yields a linear extension with at least $|T_W|=e-1-|W|$ bumps, that is,
with at most $N-1-(e-1-|W|)=N-e+|W|$ jumps. Choosing $W$ to be a minimum vertex cover, we obtain the
stated upper bound.
\end{proof}

Figure~\ref{fig:k4} shows both bounds for $K_4$. Its polygonal paths are the $16$ bumps of the
linear extension built from the cover $W=\{v_0,v_1,v_2\}$; each closed door is marked $+$ at its
corner point, and $h_2$ has~(P2) through its door cell $o_2=[10,11]$. Conversely, the unused rows
$3,7,11$ (boxed labels) lie in the blocks of $v_0,v_1,v_2$, which recovers $W$.

\subsection{A dimension-two realization}\label{subsec:plane}

In this section we realize $X_G$ as the dominance order of a point set $S_G\subset\R^2$ in
general position (Proposition~\ref{prop:plane}), which completes the proofs of
Theorems~\ref{thm:main} and~\ref{thm:reduction}. We first place every cell where the tableau draws it; this placement disagrees with $X_G$ only on pairs of cells that form a step, defined below. Two cells that form a step lie on different pages
(Lemma~\ref{lem:page}), so reflecting the cells of one page in the diagonal corrects all such pairs. A final perturbation puts the points in general position.
\paragraph{Steps.}
Two cells $b$ and $c$ are said to form a \emph{step} if their intervals
overlap and $b$ starts first and ends first, that is,
\begin{equation}\label{eq:step}
  l(b)<l(c)\le r(b)<r(c).
\end{equation}
Two cells form no step if and only if their intervals are disjoint
or nested; in particular, two cells in one row or 
column never form a step. Place each cell $b$ at $(r(b),l(b))$, where
the tableau draws it. Then $b$ is below and to the left of $c$ if and
only if $l(b)<l(c)$ and $r(b)<r(c)$, i.e., $b<c$ in $X_G$ or $b$ and $c$
form a step. Hence the cells of a set with no
step, placed in this way, have the dominance order of $X_G$ restricted
to them.

\paragraph{No steps on a single page.}
We extend the pages to all cells. A cell of an edge lies on the page of its edge. The filler
$[0,1]$ lies on the page opposite to $h_{n-1}$, and a filler $[g,g+1]$ on the page opposite to the
edge anchored at $g$ ($h_{n-1}$ for $g=e-2$), if there is one; all other fillers lie on page $0$.
We write $\pi(b)$ for the page of a cell $b$. The first part of the argument is the following
lemma. Its proof shows that two cells forming a step belong either to two chords with interleaving
endpoints, which lie on opposite sides of the cycle, or to the block of a common vertex or to the
levels outside the blocks, where the roles and the pages of the fillers put them on different pages.

\begin{lemma}\label{lem:page}
No two cells of one page form a step.
\end{lemma}

\begin{proof}
Let $b$ and $c$ be two cells that form a step, that is, satisfy~\eqref{eq:step}; we show that
they lie on different pages. To treat $h_{n-1}$ like the other edges, count the levels $0,1$ as a
block before all others and $e-2,e-1$ as a block after them, the \emph{outer blocks}, and write
$R_b$ and $C_b$ for the blocks of $l(b)$ and $r(b)$, and likewise for $c$. As the blocks are
consecutive runs of levels, \eqref{eq:step} gives
\begin{equation}\label{eq:blocks}
  R_b\le R_c\le C_b\le C_c.
\end{equation}
We use the following facts. By Proposition~\ref{prop:structure}(iii), the lines of an edge
$v_iv_k$ with $i<k$ other than $h_{n-1}$ lie in the blocks of $v_i$ and $v_k$; its connecting
cell has its row in the block of $v_i$ and its column in that of $v_k$, and each of its other
cells has both lines in one block. The lines of $h_{n-1}$ lie in the outer blocks and in those of
$v_0$ and $v_{n-1}$: its three \emph{long cells} $[1,j_0]$, $[1,e-2]$ and its anchor cell have block intervals $[R,C]$ running from the first block
to that of $v_0$, from the first block to the last, and from that of $v_{n-1}$ to the last; its
door cell $o_{n-1}$, when it has one, has both lines in one block. Every filler has both lines in
one block.

\emph{Case 1: all inequalities in~\eqref{eq:blocks} are strict.} Then $R_b<C_b$ and $R_c<C_c$,
so each of $b$ and $c$ has lines in two blocks and is a connecting cell of an edge other than
$h_{n-1}$ or a long cell of $h_{n-1}$. The block interval of $b$ contains the block $R_c$ strictly
inside it and is followed by the block $C_c$, and that of $c$ contains the block $C_b$ strictly
inside it and is preceded by the block $R_b$. No long cell fits: the block intervals of $[1,j_0]$
and of the anchor cell of $h_{n-1}$ contain no block strictly inside them, and that of $[1,e-2]$
has no block before or after it. Hence $b$ and $c$ are the connecting cells of two edges other than
$h_{n-1}$, and by~\eqref{eq:blocks} the endpoints of these edges interleave along
$v_0,\dots,v_{n-1}$. A cycle edge joins consecutive vertices and has no vertex strictly between
its endpoints, so both edges are chords; and two chords on one side of the cycle with
interleaving endpoints would cross, since a chord separates its side of the cycle into two
regions, one for each arc of the cycle between its endpoints. So the two chords lie on opposite
sides of the cycle, and $b$ and $c$ on different pages.

\emph{Case 2: some inequality in~\eqref{eq:blocks} is an equality.} Then $b$ and $c$ have a
line in a common block. Suppose first that it is the block of a vertex $v_k$. By
Proposition~\ref{prop:structure}(iii), an edge that meets a line of this block meets a window line or the anchor column of $v_k$, and
so is one of the three edges at $v_k$; and a filler with a line in this block has both lines in
it. Writing $j=j_k$ and $g=g_k$, the cells with a line in
this block are
\begin{itemize}
\item the cell $[u,j]$ of $H_k$, with $u$ in the block of $v_{k-1}$ ($u=1$ if $k=0$);
\item the cells $o_k=[j,j+1]$ and $[j,y]$ of $O_k$ if $O_k$ leaves $v_k$, or $o_k$ and
  $[w,j+1]$ if $O_k$ enters $v_k$;
\item the cell $[j+1,y']$ of $S_k$ if $S_k$ leaves $v_k$, or $[j+1,g]$ and $[w',g]$ if $S_k$
  enters $v_k$;
\item the fillers $[g,g+1]$, $[g+1,g+1]$ and, when no chord is anchored at $g$, $[g,g]$;
\end{itemize}
where $y,y'$ lie in blocks after that of $v_k$ (with $y=e-2$ or $y'=e-2$ for $h_{n-1}$, which leaves
the block of $v_{n-1}$), so $y,y'>g+1$. Moreover, $w$ or $w'$ occurs only when $z_k$ enters $v_k$;
since $G$ is simple, this requires $k\ge 2$ and the other endpoint of $z_k$ to precede $v_{k-1}$,
giving $w,w'<u<j$. We compare these intervals. Two cells of one edge in this list lie in one
line and form no step. The cells of $H_k$ and $S_k$ form no step either: $[u,j]$ ends before
$[j+1,y']$ and $[j+1,g]$ start, and is contained in $[w',g]$. The fillers $[g,g]$ and
$[g+1,g+1]$ are points and form no step, and by~\eqref{eq:step} the filler $[g,g+1]$ forms a
step only with a cell ending at $g$ or starting at $g+1$, that is, with $[j+1,g]$ or $[w',g]$,
the cells in $\col g$ of the chord anchored at $g$. Hence a step among these cells is between a
cell of $O_k$ and a cell of $H_k$ or $S_k$, which lie on different pages by the definition of the
roles, or between $[g,g+1]$ and a cell of the chord anchored at $g$, which lie on different pages
by the choice of the page of $[g,g+1]$.

Suppose now that the common block is an outer block,
whose lines are met only by $h_{n-1}$ and by the fillers there. The cells with a line in the
first outer block are $[0,0]$, $[0,1]$ and the cells $[1,j_0]$, $[1,e-2]$ of $h_{n-1}$; those
with a line in the last one are $[e-2,e-1]$, $[e-1,e-1]$ and the cells of $h_{n-1}$ in
$\col e-2$. The diagonal fillers are points, the two cells of $h_{n-1}$ lie in one line, and
by~\eqref{eq:step} the fillers $[0,1]$ and $[e-2,e-1]$ form steps only with the cells of
$h_{n-1}$ in $\row 1$ and in $\col e-2$, which lie on the opposite page by our page assignment for
these fillers. In all cases $b$ and $c$ lie on different pages.
\end{proof}

\paragraph{The folding.}
The \emph{folding} places the cell $b=[l,r]$ at the point $p_b=(r,l)$ if $\pi(b)=1$ and
$p_b=(l,r)$ if $\pi(b)=0$, and orders the points by dominance, $p<q$ if and only if both
coordinates of $p$ are smaller than those of $q$. Thus a cell of page $1$ is placed where the
tableau draws it, on or below the diagonal, and a cell of page $0$ is reflected in the diagonal,
to a point on or above it.

\begin{lemma}\label{lem:fold}
For any two cells $b$ and $c$, $p_b<p_c$ in the folding if and only if $r(b)<l(c)$. Consequently, the dominance
order of the folding is isomorphic to $X_G$.
\end{lemma}

\begin{proof}
Swapping the two coordinates of all points preserves dominance, so the reflected points of page $0$
have the same comparabilities as the points where the tableau draws them. Hence, if $b$ and $c$ lie
on one page, they form no step by Lemma~\ref{lem:page}, and $p_b<p_c$ if and only if $b<c$ in $X_G$
by the paragraph on steps. If $b$ lies on page $1$ and $c$ on page $0$, then $p_b=(r(b),l(b))$ and
$p_c=(l(c),r(c))$. Now $p_b<p_c$ means $r(b)<l(c)$ and $l(b)<r(c)$, and the first inequality implies
the second, since $l(b)\le r(b)$ and $l(c)\le r(c)$; likewise $p_c<p_b$ means $l(c)<r(b)$ and
$r(c)<l(b)$, and the second implies the first. Hence $p_b<p_c$ if and only if $r(b)<l(c)$, and
$p_c<p_b$ if and only if $r(c)<l(b)$, which are the conditions $b<c$ and $c<b$ in $X_G$. Finally, distinct cells give distinct points of the folding: a point of page $0$ off the diagonal lies
strictly above the diagonal, where no point of page $1$ lies, and a point on the diagonal comes
from the cell $[l,l]$, whichever its page. 
\end{proof}

\paragraph{General position.}
The folding is not in general position: cells in one row or column give points on one horizontal
or vertical line, which are incomparable since their intervals overlap. To keep them incomparable
we tilt every such line slightly towards the antidiagonal and scale by $e$: $S_G$ consists of the
integer points $(ex-y,\,ey-x)$ for the points $(x,y)$ of the folding.

\begin{proposition}\label{prop:plane}
The integer point set $S_G$ is in general position, and its dominance order is isomorphic to $X_G$.
\end{proposition}

\begin{proof}
The map $(x,y)\mapsto(ex-y,\,ey-x)$ preserves every strict inequality between coordinates: if
$x<x'$ then $e(x'-x)\ge e>y'-y$, as the levels lie in $\{0,\dots,e-1\}$, so $ex-y<ex'-y'$;
likewise for $y$. Hence two comparable points of the folding stay comparable, and two points with
$x<x'$ and $y>y'$ stay incomparable. Two points with $x=x'$ and $y<y'$ also stay incomparable,
since $ex-y>ex'-y'$ while $ey-x<ey'-x'$; likewise for $y=y'$. Finally, no two distinct points of
$S_G$ share a coordinate: $ex-y=ex'-y'$ gives $e(x-x')=y-y'$, which forces $x=x'$ and $y=y'$
because $|y-y'|<e$, and $ey-x=ey'-x'$ forces the same by symmetry. Hence $S_G$ is in general
position, and its dominance order is that of the folding, which is isomorphic to $X_G$ by
Lemma~\ref{lem:fold}. Its coordinates are integers of magnitude at most $e^2$, so the instance has
polynomial size.
\end{proof}

\begin{proof}[Proof of Theorems~\ref{thm:reduction} and~\ref{thm:main}]
Given an $n$-vertex simple plane cubic graph $G$ together with a Hamiltonian cycle, the point set $S_G$ can
be constructed in polynomial time. By Proposition~\ref{prop:plane}, $J(S_G)=J(X_G)$. Combining
Theorems~\ref{thm:lower} and~\ref{thm:upper}, we obtain
$J(S_G)=N-e+\VC(G)=3n/2+2+\VC(G)$, which proves Theorem~\ref{thm:reduction}. Finally, since
Minimum Vertex Cover is NP-complete on simple plane cubic graphs given with a Hamiltonian
cycle~\cite{FSS10}, deciding whether $\VC(G)\le k$ reduces in polynomial time to deciding whether
$J(S_G)\le 3n/2+2+k$. Membership in NP is immediate: a linear extension is a certificate, and its jumps can be counted
in polynomial time. This proves Theorem~\ref{thm:main}.
\end{proof}

\section{Approximation algorithm}\label{sec:approx}

In this section we give a polynomial-time $3$-approximation algorithm for the jump number of
two-dimensional orders (Corollary~\ref{cor:jump-approx}). The starting point is that the jump
number plus one equals the minimum number of chains in a partition of the point set whose
bounding boxes are pairwise disjoint. Instead of considering all such partitions, the algorithm searches
only those obtained by recursive horizontal and vertical cuts, called guillotine partitions,
and an optimal such partition can be computed by dynamic programming. A 
theorem on binary space partitioning for rectangles implies that this restriction costs at most a factor of~$3$.

Let $S\subset\R^2$ be a nonempty set of $N$ points in general position,
ordered by dominance. For each nonempty $A\subseteq S$, we denote by
$\bx A$ the smallest closed axis-parallel rectangle containing $A$.
We define a \emph{chain-rectangle partition} of $S$ as a partition into
chains whose boxes are pairwise disjoint, and write $\rho(S)$ for the
minimum number of chains in such a partition. We allow singleton chains, whose boxes consist
of a single point. By a result of Ceroi~\cite{Ceroi03}, $\rho(S)=J(S)+1$
(Proposition~\ref{prop:rho-jump} in Appendix~\ref{app:ceroi}).
A chain-rectangle partition into $k$ chains also yields a linear
extension with at most $k-1$ jumps (Lemma~\ref{lem:chain-order}).

\paragraph{Guillotine partitions.}

A \emph{guillotine partition} of a rectangle is obtained by recursively
splitting it with full horizontal or vertical cuts that avoid $S$, until
the points in each final region, or \emph{leaf}, form a chain, possibly
empty. We define its cost as the number of nonempty leaves and denote by
$\rhoG(S)$ the minimum cost of a guillotine partition of $\bx S$. 
We compute $\rhoG(S)$ by dynamic programming over rectangles determined
by coordinates of $S$.

\begin{lemma}\label{lem:guillotine-dp}
Both $\rhoG(S)$ and an optimal guillotine partition of $\bx S$ can be computed in $O(N^6)$ time.
\end{lemma}

\begin{proof}
For a rectangle $B$, write $S_B=S\cap B$ and let $f(B)$ be the minimum
cost of a guillotine partition of $B$. The validity and cost of a
partition depend only on $S_B$. For a nonempty subproblem, we may
therefore replace $B$ by its canonical rectangle $\bx{S_B}$.
Indeed, restricting a partition to $\bx{S_B}$ discards only empty
regions. Conversely, extending its cuts to $B$ preserves the point
sets in all leaves.

We may shift every cut into a gap between consecutive $x$- or
$y$-coordinates of $S_B$ without changing the point sets on either
side. We set $f(B)=0$ when $S_B$ is empty and $f(B)=1$ when $S_B$
is a nonempty chain. Otherwise, we compute $f(B)$ by minimizing the
sum of the costs of the two canonical child rectangles over all
candidate cuts.

Each canonical rectangle is determined by two $x$-coordinates and two
$y$-coordinates of $S$, giving $O(N^4)$ states. Each state has $O(N)$
candidate cuts. After sorting $S$ by its coordinates, we can scan
the points to test whether they form a chain and determine the child
rectangles in $O(N)$ time per cut. Thus the total running time is
$O(N^6)$. We store a minimizing cut at each state and recover an
optimal partition by backtracking.
\end{proof}

\paragraph{The algorithm.}

The algorithm computes an optimal guillotine partition of $\bx S$
(Lemma~\ref{lem:guillotine-dp}) and returns the chains contained in its nonempty leaves. The
following lemma shows that they form a chain-rectangle partition of $S$.

\begin{lemma}\label{lem:leaf-valid}
The nonempty leaves of any guillotine partition of $\bx S$ induce
a chain-rectangle partition of $S$. Consequently,
$\rho(S)\le\rhoG(S)$.
\end{lemma}

\begin{proof}
Since the cuts avoid $S$, the sets $S\cap B$ over the nonempty leaves $B$
partition $S$ into chains. Two distinct leaves lie on opposite sides of
the cut that first separates them, and their point sets lie strictly on
opposite sides of it because the cut avoids $S$. Therefore, their 
bounding boxes are disjoint.
\end{proof}

\paragraph{Approximation guarantee.}
We now bound $\rhoG(S)$ in terms of $\rho(S)$.

\begin{theorem}\label{thm:three-approx}
For every nonempty finite point set $S\subset\R^2$ in general position,
$\rho(S)\le\rhoG(S)\le3\rho(S)$. Thus the dynamic program is a
polynomial-time $3$-approximation for $\rho(S)=J(S)+1$.
\end{theorem}

The proof of the upper bound uses two ingredients. The first is the
following binary space partitioning theorem, which we apply to the
boxes of an optimal chain-rectangle partition.

\begin{theorem}[Berman--DasGupta--Muthukrishnan~\cite{BDM02}]
\label{thm:bdm}
Let $R$ be an axis-parallel rectangle containing $m\ge1$ pairwise
disjoint closed axis-parallel rectangles. There is a recursive
partition of $R$ by full horizontal or vertical cuts into at most
$3m$ regions such that the interior of each region intersects at most one of the
$m$ rectangles. Such a partition can be computed in $O(m\log m)$ time.
\end{theorem}

The cuts supplied by Theorem~\ref{thm:bdm} may pass through points
of $S$, whereas our guillotine partitions require cuts avoiding $S$.
We address this by enlarging the chain boxes slightly and perturbing
the cuts. The second ingredient, the following lemma, justifies the
perturbation.

\begin{lemma}\label{lem:perturb}
Let $Q_1,\dots,Q_k\subseteq R$ be pairwise disjoint closed axis-parallel
rectangles, and let $S\subset R$ be a finite point set such that no side
of any $Q_i$ is collinear with a point of $S$. Any recursive partition
of $R$ by full axis-parallel cuts in which the interior of each region intersects at
most one $Q_i$ can be perturbed into a partition with the same number
of regions such that the interior of each region still intersects at most one $Q_i$
and no cutting line passes through a point of $S$.
\end{lemma}

\begin{proof}
Suppose the supporting line of a cut $\ell$ splitting a region $Z$ passes through a point
of $S$. Since no side of a
$Q_i$ is collinear with a point of $S$, it contains no side of
any $Q_i$.
Choose $\delta>0$ smaller than the distance from this line to every
parallel line containing a side of a $Q_i$, every point of $S$
not on the line, the parallel sides of $Z$, and every parallel cut
used inside $Z$.

We translate $\ell$ by a nonzero amount smaller than $\delta$.
Its child regions change only within a strip containing no side
of a $Q_i$ and no parallel cut. We extend or shorten perpendicular
cuts to keep them full cuts of their regions. This preserves the
structure of the recursive partition and the number of regions.
No moving boundary crosses a side of any $Q_i$, so the interior of each region
intersects exactly the same rectangles as before. The translated
line avoids $S$, and we leave all other cuts fixed.
Repeating this operation eliminates all cutting lines through points of $S$.
\end{proof}

\begin{proof}[Proof of Theorem~\ref{thm:three-approx}]
The lower bound follows from Lemma~\ref{lem:leaf-valid}.
For the upper bound, fix an optimal chain-rectangle partition
$S=C_1\cup\dots\cup C_k$ with $k=\rho(S)$, and let $B_i=\bx{C_i}$.
Choose $\varepsilon>0$ smaller than half of every positive gap between
distinct $x$-coordinates or distinct $y$-coordinates of $S$.
When $k\ge2$, also choose it smaller than half the minimum
$\ell_\infty$-distance between distinct boxes $B_i$.
We expand each $B_i$ by $\varepsilon$ on all four sides, obtaining
a rectangle $Q_i$.
The rectangles $Q_i$ remain pairwise disjoint, every point of $C_i$
lies in the interior of $Q_i$, and no side of a $Q_i$ is collinear
with a point of $S$. Let $R=\bx{\bigcup_{i=1}^k Q_i}$. It contains every $Q_i$, and therefore all points of $S$ in
its interior.

We apply Theorem~\ref{thm:bdm} to the rectangles $Q_i$ inside $R$
and perturb the cuts using Lemma~\ref{lem:perturb}. We obtain at most
$3k$ regions, the interior of each intersecting at most one $Q_i$, with all cuts
avoiding $S$.
Consider a leaf region $Z$. Since the cuts avoid $S$ and $R$ contains
all points of $S$ in its interior, every point of $S$ in $Z$ lies in
the interior of $Z$. A point of $C_i$ also lies in the interior of
$Q_i$, and therefore the interior of $Z$ intersects $Q_i$. As it
intersects at most one $Q_i$, the points of $S$ in $Z$ belong to a
single chain $C_j$. Thus the points in each nonempty leaf form a chain.

We restrict the cuts and regions to $\bx S$ and discard cuts that
miss it. This gives a guillotine partition with at most $3k$ nonempty
leaves, proving $\rhoG(S)\le3\rho(S)$.
Lemma~\ref{lem:guillotine-dp} gives the claimed polynomial-time
approximation algorithm.
\end{proof}

\paragraph{From chain-rectangle partitions to linear extensions.}
The algorithm returns a chain-rectangle partition. The following lemma
turns it into a linear extension.  This result is implicit in the work of Chaty and
Chein~\cite{CC79} and of Ceroi~\cite{Ceroi03}. The proof works by contracting each chain and ordering
the contracted graph topologically, as Chaty and Chein~\cite{CC79} do
for matchings in bipartite orders.

\begin{lemma}\label{lem:chain-order}
Let $C_1,\dots,C_k$ be a chain-rectangle partition of $S$. Then some
linear extension of $S$ lists the chains one after another, each in
dominance order. It has at most $k-1$ jumps and can be computed in
polynomial time.
\end{lemma}

\begin{proof}
Let $\bx{C_i}=[a_i,b_i]\times[c_i,d_i]$. For $i\ne j$, we say that $C_i$
\emph{precedes} $C_j$ if $a_i<b_j$ and $c_i<d_j$. If a point of $C_i$ is
smaller than a point of $C_j$, then $\min C_i<\max C_j$, and since these
are the corners $(a_i,c_i)$ and $(b_j,d_j)$ of the boxes, $C_i$ precedes
$C_j$. We show below that this relation has no directed cycle.
We can then list the chains in a topological order of the relation, each
in dominance order. This is a linear extension, and its jumps occur only
between consecutive chains.

Suppose that $C_i$ precedes $C_j$. Their boxes are disjoint, so the
projections of the two boxes onto one of the axes are disjoint: one of
$b_i<a_j$, $b_j<a_i$, $d_i<c_j$, $d_j<c_i$ holds. The second and the
fourth contradict $a_i<b_j$ and $c_i<d_j$. Hence $b_i<a_j$ or $d_i<c_j$,
and we say that $C_i$ is \emph{left of} or \emph{below} $C_j$,
respectively. In both cases $C_j$ does not precede $C_i$, as
that requires $a_j<b_i$ and $c_j<d_i$.

Suppose that the relation has a directed cycle, and take a shortest one.
By the previous paragraph, it has at least three chains. If each chain $C_i$ of the cycle is left
of the next one $C_j$, then $a_i\le b_i<a_j$, so the values of $a$
increase strictly around the cycle, which is impossible. Likewise, not
every chain of the cycle is below the next one. Hence the cycle has
consecutive chains $C_i$, $C_j$, $C_h$ such that $C_i$ is below $C_j$
and $C_j$ is not below $C_h$, so $C_j$ is left of $C_h$. Then
$a_i<b_j<a_h\le b_h$ and $c_i\le d_i<c_j<d_h$, where $a_i<b_j$ and
$c_j<d_h$ hold because $C_i$ precedes $C_j$ and $C_j$ precedes $C_h$.
Thus $C_i$ precedes $C_h$, and skipping $C_j$ gives a shorter cycle, a
contradiction.
\end{proof}

Since $\rho(S)=J(S)+1$, Theorem~\ref{thm:three-approx} and Lemma~\ref{lem:chain-order} give a
linear extension with at most $3\rho(S)-1=3J(S)+2$ jumps. Running the algorithm on three copies
of $S$ removes the additive term.
\begin{corollary}\label{cor:jump-approx}
There is a polynomial-time $3$-approximation algorithm for the jump
number of two-dimensional orders.
\end{corollary}

\begin{proof}
We first compute a realizer of the poset in polynomial time, which gives a point set $S$ in
general position. We construct three translated copies of $S$, placing
each copy strictly above and to the right of the preceding one, and
denote their union by $Q$. Every linear extension lists the copies one after another, with
a bump between consecutive copies, so $J(Q)=3J(S)$.

We apply the algorithm to $Q$ and obtain a partition into at most
$3\rho(Q)=3(J(Q)+1)=9J(S)+3$ chains. By Lemma~\ref{lem:chain-order}, we recover a linear extension
of $Q$ with at most $9J(S)+2$ jumps. Since there are only bumps between copies, restricting it to the copy with fewest jumps gives a linear extension of $S$ with at most
$\lfloor(9J(S)+2)/3\rfloor=3J(S)$ jumps.
\end{proof}

\begin{credits}
\subsubsection{\ackname}
We used Claude (Anthropic; models Opus~5, Opus~5.5, Fable~5 and Fable~5.1)
to assist with exploring conjectures, writing and running verification code,
drafting and revising proofs, text and figure-generating scripts, searching
the literature, and auditing the manuscript. The tool materially affected
Sections~\ref{sec:tableau}--\ref{sec:approx}. Most of the work was done
interactively, with the authors directing each step. The authors verified the
correctness and originality of all content, including references.
\end{credits}
\bibliographystyle{splncs04}
\bibliography{references}

\appendix

\section{Auxiliary proofs}\label{app:pairing}

\paragraph{Proofs of the bump lemmas.}
Let $(s_1,t_1),\dots,(s_m,t_m)$ be the bumps of a linear extension $L$
in the order in which they appear along $L$, satisfying~\eqref{eq:gaps}.

\begin{replemma}{lem:count}[{\cite[Theorem~2]{Mit91}}]
Distinct bumps of a linear extension $L$ use distinct columns and rows. Hence $L$
has $e-1-|\Urow(L)|$ bumps and $N-e+|\Urow(L)|$ jumps.
\end{replemma}

\begin{proof}
By~\eqref{eq:gaps}, the indices of the used columns, $r(s_1),\dots,r(s_m)$, are strictly increasing,
as are the indices of the used rows, $l(t_1),\dots,l(t_m)$. Therefore, the $m$ bumps use $m$
distinct columns among $\col 0,\dots,\col e-2$ and $m$ distinct rows among $\row 1,\dots,\row e-1$.
It follows that $m=e-1-|\Urow(L)|$, and hence $L$ has $N-1-m=N-e+|\Urow(L)|$ jumps.
\end{proof}

\begin{replemma}{lem:pairing}[{\cite[p.~126]{Mit91}}]
For every linear extension $L$, the unused lines other than $\row 0$ and $\col e-1$ can be
partitioned into $|\Urow(L)|$ pairs of adjacent lines.
\end{replemma}

\begin{proof}
Write $r_i=r(s_i)$ and $l_i=l(t_i)$, so that $r_1<l_1\le r_2<l_2\le\dots\le r_m<l_m$
by~\eqref{eq:gaps}. Consider the alternating \emph{line path}
$\col 0,\allowbreak\row 1,\allowbreak\col 1,\allowbreak\row 2,\allowbreak\dots,\allowbreak\col e-2,\allowbreak\row e-1$ formed by all lines other than $\row 0$ and
$\col e-1$, in which consecutive lines are adjacent. Because $\row k$ immediately precedes $\col k$
along this path, the inequalities~\eqref{eq:gaps} imply that the used lines appear along the path in
the alternating order $\col r_1, \row l_1, \col r_2, \row l_2, \dots, \col r_m, \row l_m$.
Consequently, the unused lines on the path form maximal contiguous stretches of two types:
\begin{itemize}
\item inside a bump $(s_i,t_i)$, between $\col r_i$ and $\row l_i$, consisting of the lines
$\row k,\col k$ for $r_i<k<l_i$;
\item outside the bumps (before $\col r_1$, between $\row l_i$ and $\col r_{i+1}$, or after
$\row l_m$), consisting of the lines $\col k-1,\row k$ for $1\le k\le r_1$, for $l_i<k\le r_{i+1}$,
or for $l_m<k\le e-1$, respectively (or for all $1\le k\le e-1$ when $m=0$).
\end{itemize}
Pairing consecutive lines within each stretch yields the pairs $\{\row k,\col k\}$ inside a bump and
$\{\col k-1,\row k\}$ outside the bumps. Each such pair consists of two adjacent lines and contains
a unique unused row $\row k$ with $1\le k\le e-1$. Since every unused row in $\Urow(L)$ belongs to
exactly one stretch, these pairs partition the unused lines other than $\row 0$ and $\col e-1$ into
$|\Urow(L)|$ disjoint pairs.
\end{proof}

\begin{replemma}{lem:p1p2}[{\cite[Lemma~7]{Mit91}}]
For every linear extension $L$, every unsaturated component has property (P1) or (P2) with
respect to $L$.
\end{replemma}

\begin{proof}
Let $C$ be an unsaturated component and let $L$ be a linear extension. Within any line of the
tableau, the occupied cells form a path in the tableau graph. Thus, for every line met by $C$, all
occupied cells in that line belong to $C$ and induce a path with one fewer edge than the number of
cells. Summing over the $\ell$ lines met by $C$ counts each cell of $C$ twice (once for its row and
once for its column), so the number of edges in $C$ is $2|C|-\ell$. Because $C$ is unsaturated, it
is a tree and therefore has $|C|-1$ edges, which gives $2|C|-\ell=|C|-1$, or $\ell=|C|+1$.

Suppose that $C$ does not satisfy~(P1). Then all $\ell=|C|+1$ lines met by $C$ are used by $L$.
Since every cell in a line met by $C$ belongs to $C$, each of these $|C|+1$ lines is used through
some cell of $C$. By the pigeonhole principle, some cell $p\in C$ is used through both its row
$\row l(p)$ and its column $\col r(p)$, and since each cell of $C$ contains a single element, $p=t_k=s_{k+1}$ for two consecutive bumps of
$L$. Since $C$ has no diagonal cell, we have $l(p)<r(p)$. By~\eqref{eq:gaps}, every column used
before $\col r(p)=\col r(s_{k+1})$ has index at most $r(s_k)<l(t_k)=l(p)$, and every row used after
$\row l(p)=\row l(t_k)$ has index at least $l(t_{k+1})>r(s_{k+1})=r(p)$. Therefore, the columns
$\col l(p),\dots,\col r(p)-1$ and the rows $\row l(p)+1,\dots,\row r(p)$ are all unused by $L$, so
$C$ satisfies~(P2) via the cell $[j,j+q]=[l(p),r(p)]$.
\end{proof}

\section{Ceroi's characterization of the jump number}\label{app:ceroi}

We use the notation of Section~\ref{sec:approx}. We call a nonempty
chain $C\subseteq S$ \emph{convex} if it contains every $x\in S$ with
$\min C\le x\le\max C$. Equivalently, $\bx C\cap S=C$, since the points
in $\bx C$ are precisely those between $\min C$ and $\max C$ in the
dominance order. Ceroi proved the following.

\begin{theorem}[Ceroi~\cite{Ceroi03}]\label{thm:ceroi}
Let $S\subset\R^2$ be a nonempty finite point set in general position,
and assign to each chain $C$ the weight $|C|-1$. Then $N-1-J(S)$ is the
maximum total weight of a family of convex chains with pairwise disjoint
boxes.
\end{theorem}

Ceroi works with the rank coordinates of a realizer. Since box
intersections depend only on the relative order of the coordinates, his
result applies to any point set in general position. From it we derive the identity used in
Section~\ref{sec:approx}.

\begin{proposition}\label{prop:rho-jump}
For every nonempty finite point set $S\subset\R^2$ in general position,
$\rho(S)=J(S)+1$.
\end{proposition}

\begin{proof}
Let $C_1,\dots,C_k$ be a chain-rectangle partition of $S$.
Any point of $S$ in $\bx{C_i}$ belongs to some chain $C_j$ and hence
to $\bx{C_j}$. Since the boxes are pairwise disjoint, $j=i$.
Thus every $C_i$ is convex, and the family has total weight
$\sum_{i=1}^k(|C_i|-1)=N-k$.
Theorem~\ref{thm:ceroi} gives $N-k\le N-1-J(S)$, so $\rho(S)\ge J(S)+1$.

Conversely, consider a family of convex chains with pairwise disjoint
boxes and total weight $N-1-J(S)$. Their boxes contain no other points
of $S$. We add each remaining point as a singleton chain, obtaining
a chain-rectangle partition with
$N-(N-1-J(S))=J(S)+1$ chains.
Hence $\rho(S)\le J(S)+1$.
\end{proof}

\end{document}